\documentclass[10pt]{article}
\usepackage{lmodern}
\usepackage{xcolor}
\usepackage{amsfonts,amsmath,amssymb,amsthm}
\usepackage[pdftex]{graphicx}
\usepackage[hmargin=1in,vmargin=1in]{geometry}
\usepackage{natbib}
\usepackage{setspace}
\usepackage{enumerate}
\usepackage[title]{appendix}
\usepackage[colorlinks,citecolor=blue,hypertexnames=false]{hyperref}
\usepackage{etoolbox}
\usepackage{booktabs}
\usepackage{multirow}
\usepackage[T1]{fontenc}
\allowdisplaybreaks

\renewcommand{\qed}{\rule{2mm}{2mm}}
\newcommand{\indep}{\perp \!\!\! \perp}

\newtheorem{Theorem}{Theorem}[section]
\theoremstyle{definition}
\newtheorem{example}{Example}[section]
\newtheorem{remark}{Remark}[section]

\AtEndEnvironment{remark}{~\qed}
\AtEndEnvironment{example}{~\qed}

\begin{document}
\title{Quantifying Identifying Power on a Common Domain}

\author{Yuehao Bai \\
Department of Economics \\
University of Southern California \\
\url{yuehao.bai@usc.edu}
\and
Azeem M.\ Shaikh \\
Department of Economics \\
University of Chicago \\
\url{amshaikh@uchicago.edu}
\and
Edward J.\ Vytlacil \\
Department of Economics \\
Yale University \\
\url{edward.vytlacil@yale.edu}
}
\maketitle
\begin{spacing}{1.2}
\begin{abstract}
We provide a general framework for quantifying the identifying power of an assumption. In particular, we characterize the range of reductions in the width of the identified set for a parameter of interest over the common domain of the two models, i.e., the set of distributions of the observable variables that can be rationalized both with and without the assumption. The maximum reduction is strictly positive if and only if the assumption strictly reduces the identified set for some distribution in the common domain.  The minimum reduction is strictly positive if and only if it does so for every such distribution. We introduce identifying power profiles, which characterize how this range varies with particular features of the distribution of the observable variables.
We consider models in which a finite vector of observable probabilities is a known linear function of a finite vector of latent probabilities that satisfy a finite collection of linear restrictions. For parameters that are linear in the latent probabilities and for certain linear-fractional parameters, we show that both endpoints of this range can be computed by solving a finite collection of linear programs.  In our first application, we study the identifying power of instrument monotonicity beyond instrument exogeneity. In our second application, we consider combining experimental and observational data drawn from two possibly distinct populations and study the identifying power of an upper bound on the total variation distance between their distributions of latent variables. Both applications illustrate how our computational procedure can lead to conjectures that are subsequently established analytically.
\end{abstract}
\end{spacing}


\thispagestyle{empty}
\newpage
\setcounter{page}{1}

\section{Introduction} \label{sec:intro}

We consider models in which a finite vector of observable probabilities is a known linear function of a finite vector of latent probabilities that satisfy a finite collection of linear restrictions. We study whether additional linear restrictions on these latent probabilities have identifying power for a parameter of interest.
We refer to the set of distributions of the observable variables that can be rationalized both with and without the additional restrictions as the \emph{common domain} of the two models. Following \citet{bai2026identifying}, we say that the additional restrictions have identifying power for the parameter of interest if imposing them strictly reduces the identified set for that parameter for some distribution in the common domain. Restricting attention to the common domain allows us to distinguish between tightening the identified set and rejecting the model imposing the additional restrictions. We characterize the maximum and minimum reductions in the width of the identified set over the common domain. The former allows us to determine whether the additional restrictions strictly tighten the identified set for some distribution in the common domain, and the latter whether they do so for every distribution in the common domain. We further study how these quantities depend on particular features of the distribution of the observable variables.

A wide variety of assumptions considered in the literature can be represented as linear restrictions on the probabilities of latent variables. Consider, for example, the analysis of treatment effects using instrumental variables. In that setting, the latent variables consist of potential outcomes and potential treatments. Following \citet{bai2026inference}, we refer to the vector of these variables as the response type.  As discussed in that paper, restrictions on noncompliance in randomized experiments, instrument monotonicity and its generalizations, revealed preference restrictions on treatment choices, and monotone treatment response can all be represented as linear restrictions by requiring that certain response types occur with probability zero. Relaxations of these assumptions of the sort considered in sensitivity analyses can also be expressed as linear restrictions. For example, one may impose an upper bound on the proportion of defiers in the population instead of assuming that there are no defiers, or an upper bound on the probability of harm from treatment instead of assuming that treatment is harmless.  

As another example, consider combining data drawn from two possibly distinct populations.  The data may come from two randomized trials, two observational studies, or, as in our second application below, a randomized trial and an observational study.  The assumption that the latent variables have the same distribution in the two populations can be represented by linear equalities requiring that the two distributions assign the same probability to every event. One may relax this assumption by requiring that the probabilities assigned to any given event differ by at most a specified amount. This collection of linear inequalities is equivalent to imposing an upper bound on the total variation distance between the two distributions.

To illustrate the question of identifying power, return to the instrumental-variable setting and suppose that both the treatment and the instrument are binary.  When the outcome is also binary, it follows from the analyses of \citet{balke1997bounds} and \citet{kamat2019identifying} that instrument monotonicity has identifying power beyond instrument exogeneity for the probabilities of benefiting from and being harmed by treatment, but has no identifying power for their difference, which in this case coincides with the average treatment effect. As we show below, instrument monotonicity has identifying power for this difference, referred to as the relative treatment effect by \citet{LuZhangDing2020}, when the outcome takes at least three ordered values.  We further show how the maximum amount by which instrument monotonicity can move either endpoint of the identified set depends on the shares of always-takers, never-takers, and compliers in the population.

In some settings, such as the instrumental-variable model with a binary outcome, treatment, and instrument described above, it is possible to determine   whether additional restrictions have identifying power by directly comparing expressions for the sharp bounds over the common domain. As we illustrate below, evaluating these expressions outside the common domain can misleadingly suggest that imposing additional restrictions tightens the bounds or, perhaps more surprisingly, widens them. Even when attention is restricted to the common domain, such comparisons can quickly become cumbersome. For example, with six ordered outcome values, the sharp lower bound on the relative treatment effect under instrument exogeneity alone is given on its domain by the maximum of $2{,}638$ affine functions of the observable probabilities, compared with only $15$ when instrument monotonicity is imposed as well. The common domain is characterized by $12$ linear inequalities in addition to the usual probability restrictions. Thus, instrument monotonicity can strictly increase the lower bound if and only if there exists a vector of observable probabilities satisfying these restrictions at which at least one of the $15$ affine functions strictly exceeds each of the $2{,}638$ affine functions. Whether such a vector exists is difficult to determine by direct inspection.

In this paper, we provide a general procedure for making such comparisons. For parameters that are linear in the probabilities of the latent variables, we show that the maximum and minimum reductions in the width of the identified set can each be characterized by solving a finite collection of linear programs. Importantly, to characterize the maximum reduction, our procedure requires expressions for the sharp bounds only under the model imposing the additional restrictions. In the example above, for instance, we can determine the maximum increase in the lower bound by solving $15$ linear programs without ever deriving the $2{,}638$ affine functions or the $12$ inequalities characterizing the common domain. To characterize the minimum reduction, the roles of the two models are reversed. Both calculations can be carried out holding fixed any collection of features of the distribution of the observable variables that are affine in the observable probabilities. We further extend our analysis to certain linear-fractional parameters.

Our analysis is related to a large literature that uses linear programming to characterize identified sets in models with discrete latent variables. Two early contributions to this literature of particular relevance to our applications are \citet{balke1997bounds} and \citet{TianPearl2000}. The question typically addressed in this literature is how to characterize the identified set for a parameter of interest under a given set of assumptions and at a given distribution of the observable variables. Our interest is instead in comparing identified sets under alternative assumptions over all distributions of the observable variables consistent with both sets of assumptions. Questions concerning the identifying power of particular assumptions for particular parameters have been studied, for example, by \citet{balke1997bounds}, \citet{MachadoShaikhVytlacil2019}, \citet{kamat2019identifying}, and \citet{bai2026identifying}.
Our contribution is to provide a general framework for quantifying the identifying power of additional restrictions. In particular, we characterize the range of reductions in the width of the identified set over the common domain of the two models. We introduce identifying power profiles to study how this range varies with particular features of the distribution of the observable variables. For a broad class of models and parameters, we show that the maximum and minimum such reductions can each be characterized by solving a finite collection of linear programs.
 
We illustrate the usefulness of our results in two settings. In the first, we return to the questions concerning instrument monotonicity posed above. In the second, we consider the identifying power of restrictions on the total variation distance between the distributions of latent variables in two possibly distinct populations from which experimental and observational data are drawn. Both applications illustrate how our computational procedure can be used to arrive at conjectures that can subsequently be established analytically.

\section{Setup and Notation}

Let $p \in [0, 1]^{K_p}$ denote a vector of probabilities for observable variables, and let $q \in [0, 1]^{K_q}$ denote a vector of probabilities for latent variables. We consider models, indexed by $m$, where each model is the restriction $q \in \mathbf Q_m$ for a specified polyhedron $\mathbf Q_m \subseteq [0, 1]^{K_q}$, and where a given $q$ rationalizes a given $p$ if and only if $Mq = p$, with $M$ a known matrix that does not depend on $p$ or $q$ and is common to the models being compared. Thus, the set of $q$ that satisfy model $m$ and rationalize $p$ is
\begin{equation} \label{eq:setup-feasible}
\mathcal Q_m(p) = \{q \in \mathbf Q_m:Mq = p\}~.
\end{equation}
We say that model $m$ can rationalize $p$ if $\mathcal Q_m(p) \neq \emptyset$. The set of $p$ that can be rationalized by model $m$, which we call the \emph{domain} of model $m$, is 
\begin{equation} \label{eq:setup-domain}
\mathbf P_m = \{p \in [0, 1]^{K_p}:\mathcal Q_m(p) \neq \emptyset\} = [0, 1]^{K_p} \cap M\mathbf Q_m~,
\end{equation}
where $M \mathbf Q_m := \{Mq: q \in \mathbf Q_m\}$.
We assume throughout that every model under consideration can rationalize at least one vector of observable probabilities, i.e., that $\mathbf P_m$ is nonempty. Since $\mathbf Q_m$ is a compact polyhedron, its linear image $M\mathbf Q_m$ is also a compact polyhedron. Thus, $\mathbf P_m$ is a nonempty compact polyhedron, as is $\mathcal Q_m(p)$ for every $p\in\mathbf P_m$.

Our main analysis considers scalar parameters that are linear in $q$:
\[ \theta(q) = a' q~, \]
where $a \in \mathbb R^{K_q}$ is a fixed, known vector. For such a parameter, the identified set under model $m$ is
\begin{equation} \label{eq:setup-idset}
\Theta_m(p) = \{\theta(q):q \in \mathcal Q_m(p)\}~.
\end{equation}
Consider a base model $A$ and a stronger model $B$ that imposes additional restrictions in the sense that $\mathbf Q_B \subsetneqq \mathbf Q_A$. It follows that $\mathbf P_B \subseteq \mathbf P_A$, and that, for every $p$, $\mathcal Q_B(p) \subseteq \mathcal Q_A(p)$ and
\begin{equation} \label{eq:setup-subset}
\Theta_B(p) \subseteq \Theta_A(p)~.
\end{equation}
Whether that inclusion is ever strict, and by how much, is the \emph{identifying power} of the extra restrictions: following \citet{bai2026identifying}, model $B$ has identifying power for $\theta$ relative to $A$ if it can strictly reduce the identified set for $\theta$ without making it empty:
\begin{equation} \label{eq:setup-ipower1}
\emptyset \neq \Theta_B(p) \subsetneqq \Theta_A(p) \qquad \text{for some } p \in [0, 1]^{K_p}~.
\end{equation}
For linear parameters, the identified set evaluated at a given $p$ is nonempty if and only if $p$ can be rationalized by model $m$:
\begin{equation} \label{eq:common-domain}
\Theta_m(p) \neq \emptyset \quad \Longleftrightarrow \quad \mathcal Q_m(p) \neq \emptyset \quad \Longleftrightarrow \quad p \in \mathbf P_m~,    
\end{equation}
and thus, using $\mathbf P_B \subseteq \mathbf P_A$, we can equivalently say that model $B$ has identifying power for a linear parameter $\theta$ relative to model $A$ if
\[ \Theta_B(p) \subsetneqq \Theta_A(p) \qquad\text{for some }p \in \mathbf P_B~. \]
Because $\mathbf P_B \subseteq \mathbf P_A$,  $\mathbf P_B$ is the set of $p$ that can be rationalized by both models. We  thus refer to $\mathbf P_B$ as  their \emph{common domain}. Restricting the comparison of identified sets to the common domain distinguishes tightening the identified set from rejecting the stronger model.

Besides parameters linear in $q$, we will also consider certain linear-fractional parameters
\[ \theta(q) = \frac{a' q}{b' q}~, \]
where $a, b \in \mathbb R^{K_q}$ are fixed vectors, and the denominator is identified under the weaker model as an affine function of $p$. For such parameters, we consider the identifying power of the stronger model over those $p$ in the common domain for which the denominator is at least $\varepsilon$, for some fixed $\varepsilon>0$.

In the examples below, $P$ and $Q$ denote distributions of observed variables and latent response types, with population subscripts when needed. We write $P \{\cdot\}$ and $Q \{\cdot\}$ for probabilities and $\mathbb E_P[\cdot]$ and $\mathbb E_Q[\cdot]$ for expectations.

\begin{example}[Instrumental-Variable Models with Restrictions on Response Types] \label{ex:setup-iv}
Following the finite-outcome setup of \citet{bai2026inference}, consider an observed outcome $Y$, treatment $D$, and instrument $Z$, with finite supports $\mathcal Y$, $\mathcal D$, and $\mathcal Z$. We take $Y$ to be real valued, $\mathcal{Y} \subset \mathbb R$. Let $Y(d) \in \mathcal Y$ denote the potential outcome under treatment receipt $d$, and let $D(z) \in \mathcal D$ denote potential treatment receipt under assignment $z$. As usual, we assume the consistency and exclusion conditions:
\begin{equation} \label{eq:potential}
Y = \sum_{d \in \mathcal D} Y(d) I \{D = d\} \text{~~and~~} D = \sum_{z \in \mathcal Z} D(z) I \{Z = z\}~,
\end{equation}
where $I \{\cdot\}$ denotes the indicator function. Define outcome and treatment response types by
\[ R_o = (Y(d):d \in \mathcal D), \qquad R_t = (D(z):z \in \mathcal Z)~, \]
and let $R = (R_o, R_t)$, where $R \in \mathcal{R} \equiv \mathcal Y^{|\mathcal D|} \times \mathcal D^{|\mathcal Z|}$. The possible values of \(R_t\) are referred to as response types by \citet{heckman2018unordered} and define what \citet{FrangakisRubin2002} refer to as principal strata.  Let $Q$ denote the distribution of $R$, and let $P$ denote the distribution of $(Y, D, Z)$. We maintain instrument exogeneity, $R \perp \!\!\! \perp Z$, and assume that $P \{Z = z\} > 0$ for every $z \in \mathcal Z$. Let $q_r = Q \{R = r\}$ and let $q$ collect these probabilities over $r \in \mathcal R$. Let $p$ collect the conditional probabilities
\[ p_{yd \mid z} = P \{Y = y, D = d \mid Z = z\}~, \qquad (y, d, z) \in \mathcal Y \times \mathcal D \times \mathcal Z. \]
Writing $r = (r_o, r_t)$, with $r_o = (y(d):d \in \mathcal D)$ and $r_t = (d(z):z \in \mathcal Z)$, consistency and instrument exogeneity imply $Mq = p$ with $M$ having entries
\[ M_{(y, d, z), r} = I \{y(d) = y, \ d(z) = d\}~. \]

A model $m$ further restricts the response types by imposing $Q \{ R \in \mathcal{R}_m\} = 1$ where $\mathcal R_m \subseteq \mathcal R$, so that
\begin{equation} \label{eq:setup-iv-type-model}
\mathbf Q_m = \left \{ q \in [0, 1]^{|\mathcal R|}: \mathbf 1' q = 1, \ q_r = 0\text{ for every }r \notin \mathcal R_m \right \} .
\end{equation}
If $\mathcal R_B \subseteq \mathcal R_A$, then $\mathbf Q_B \subseteq \mathbf Q_A$. For a specified function $g:\mathcal R \to \mathbb R$, the parameter $\mathbb E_Q[g(R)] = \sum_r g(r)q_r$ is linear in $q$.
 
We  develop the special case of this model where $D$ and $Z$ are binary, $\mathcal R_A = \mathcal R$, and
\[ \mathcal R_B = \{r \in \mathcal R:d(1) \geq d(0)\}, \]
so that model $B$ adds instrument monotonicity to exogeneity. We consider the following parameters: the average treatment effect (ATE), $\mathbb{E}_Q[Y(1) - Y(0)]$; the relative treatment effect (RTE), $Q \{Y(1) > Y(0)\} - Q \{Y(1) < Y(0)\}$; and, when $\mathcal Y = \{0, 1\}$, the probability of benefit, $Q \{Y(1) = 1, Y(0) = 0\}$, also called the probability of necessity and sufficiency (PNS) by \citet{Pearl1999} and \citet{TianPearl2000}.
\end{example}

\begin{example}[Data combination across populations] \label{ex:setup-data-combination}
Consider two populations, indexed by $s \in \{0, 1\}$, and a latent response type $R$ taking values in a common finite set $\mathcal R$. Let $Q_s$ denote the distribution of $R$ in population $s$, and let $P_s$ denote the distribution of the observed variables in that population. Let $q_{s, r} = Q_s \{R = r\}$ and let $q_s$ collect these probabilities over $r \in \mathcal R$. Thus $q_s \in [0, 1]^{|\mathcal R|}$ and $\mathbf 1' q_s = 1$.

Let $p_s$ collect probabilities under $P_s$, which may include conditional probabilities. Suppose that, for $s \in \{0, 1\},$ a given $q_s$ rationalizes a given $p_s$ if and only if $M_s q_s = p_s,$ with $M_s$ a known matrix that does not depend on $p_s$. Stacking $q = (q_0', q_1')'$ and $p = (p_0', p_1')'$, we have
\[ Mq = p, \qquad M =
\begin{pmatrix}
M_0 & 0 \\
0 & M_1
\end{pmatrix}~. \]
We focus on parameters of population $0$, so that the parameter depends only on $q_0$. For example, for a specified function $g:\mathcal R \to \mathbb R$, a linear parameter has the form $\theta(q) = \mathbb E_{Q_0}[g(R)] = a_0' q_0$, where $a_{0, r} = g(r)$.

We compare models that impose different restrictions on how much the two latent distributions may differ. For $\eta \in [0, 1]$, define
\begin{equation} \label{eq:setup-tv-model}
\mathbf Q_\eta = \left \{ (q_0', q_1')' \in [0, 1]^{2|\mathcal R|}: \mathbf 1' q_0 = \mathbf 1' q_1 = 1, \ d_{\mathrm{TV}}(q_0, q_1) \leq \eta \right \}~,
\end{equation}
where
\[ d_{\mathrm{TV}}(Q_0, Q_1) = d_{\mathrm{TV}}(q_0, q_1) = \frac12\sum_{r \in \mathcal R}|q_{0, r} - q_{1, r}|~. \]
Using the standard auxiliary-variable representation of absolute values \citep[Section 1.3, p.~18]{bertsimas1997introduction}, the restriction $d_{\mathrm{TV}}(q_0, q_1) \le \eta$ is equivalent to the existence of $w \ge 0$ satisfying
\[ q_0 - q_1 \le w, \qquad q_1 - q_0 \le w, \qquad \mathbf 1' w \le 2\eta~. \]
Thus $\mathbf Q_\eta$ is a projection of a polyhedron and is therefore itself a polyhedron.

For $0 \leq \eta_B \leq \eta_A \leq 1$, we have $\mathbf Q_{\eta_B} \subseteq \mathbf Q_{\eta_A}$. Reducing $\eta$ strengthens the restriction relating the two populations. At $\eta = 0$, the restriction is $q_0 = q_1$. At $\eta = 1$, the total-variation restriction is vacuous. Provided $p_1$ can be rationalized by some probability vector $q_1$, the identified set for a parameter of $q_0$ is then the same as that obtained using $p_0$ alone.

To interpret the magnitude of $\eta$, recall that
\[ d_{\mathrm{TV}}(q_0,q_1) = \max_{\mathcal A\subseteq\mathcal R} \left|Q_0\{R\in\mathcal A\}-Q_1\{R\in\mathcal A\}\right|~. \]
Thus, $\eta$ bounds the absolute difference between the two populations in the proportion of individuals belonging to any specified collection of response types.  More generally, for any $g:\mathcal R\to\mathbb R$, we have
\[ \left|\mathbb E_{Q_0}[g(R)]-\mathbb E_{Q_1}[g(R)]\right| \leq \eta \left(\max_{r\in\mathcal R}g(r) -\min_{r\in\mathcal R}g(r)\right)~. \]

We consider special cases of this example with a randomized trial with perfect compliance in population $0$ and an observational study in population $1$, with binary treatment and outcomes. Let $Z \in \{0, 1\}$ denote randomized treatment assignment in the trial. We take
\[ R = (Y(0), Y(1), D^{\mathrm{obs}}) \in \{0, 1\}^3~, \]
where $D^{\mathrm{obs}}$ denotes the treatment a unit would receive under the observational assignment mechanism. This response type is defined for units in both populations, including units whose treatment is instead randomly assigned in the trial.

In population $0$, $Z$ is independent of $R$, with both assignment values having positive probability. Under perfect compliance in the trial and consistency in both populations, the observed variables satisfy
\[ (Y, D) =
\begin{cases}
\bigl ( Y(Z), Z \bigr ), & \text{in population }0~, \\[3pt]
\bigl ( Y(D^{\mathrm{obs}}), D^{\mathrm{obs}} \bigr ), & \text{in population }1~.
\end{cases} \]
Let $p_0$ collect the conditional probabilities and $p_1$ the joint probabilities
\[ p_{0, y \mid d} = P_0 \{Y = y \mid D = d\}~, \qquad p_{1, yd} = P_1 \{Y = y, D = d\}~, \qquad y, d \in \{0, 1\}~. \]
Writing $r = (y_0, y_1, d^{\mathrm{obs}})$, the corresponding observation matrices have entries
\[ (M_0)_{(y, d), r} = I \{y_d = y\}~, \qquad (M_1)_{(y, d), r} = I \{d^{\mathrm{obs}} = d, \ y_d = y\}~. \]
Thus $M_0q_0 = p_0$ and $M_1q_1 = p_1$. We consider two parameters in population $0$: PNS, $Q_0 \{Y(1) = 1, Y(0) = 0\}$, and the persuasion rate of \citet{JunLee2023},
\[ Q_0 \{Y(1) = 1 \mid Y(0) = 0\} = \frac{Q_0 \{Y(1) = 1, Y(0) = 0\}} {Q_0 \{Y(0) = 0\}}~. \]
The trial identifies the denominator as $Q_0 \{Y(0) = 0\} = p_{0, 0 \mid 0}$. Thus, for any $\eta$, the persuasion rate is a linear-fractional parameter with an identified denominator, provided $p_{0, 0 \mid 0} > 0$.


Several papers study the combination of experimental and observational data under an external validity assumption that, in the absence of covariates, corresponds to $\eta=0$ in our example. \cite{TianPearl2000} derive sharp bounds on probabilities of causation in this setting. \cite{LiPearl2023} study the expected improvement in the bounds on PNS from supplementing experimental data with observational data under distributional assumptions on features of the observational distribution. \cite{sakaguchi2026identification} characterizes when combining experimental and observational data strictly tightens bounds on a variety of distributional treatment effect parameters. In Section \ref{sec:data-combination-power}, we relax this external validity assumption and characterize how the maximal and minimal reductions in the width of the identified set vary with $\eta$.

Our analysis is also related to that of \citet{christensen2023counterfactual}, who study the sensitivity of counterfactuals to parametric assumptions on the distribution of latent variables by allowing this distribution to vary over neighborhoods of a specified parametric distribution. By contrast, we restrict the distance between two unknown distributions of latent variables, both of which may be partially identified.
\end{example}

\section{Identified Sets and Their Domain} \label{sec:sharp-bounds}

Fix two models such that $\mathbf Q_B \subsetneqq \mathbf Q_A$. In this section, we illustrate that in studying the identifying power of model $B$ versus model $A$ for a parameter $\theta$, it is important to restrict attention to the common domain $\mathbf P_B$. Throughout this section, we consider the linear parameter $\theta(q) = a' q$. For $p \in \mathbf P_m$, the set $\mathcal Q_m(p)$ is nonempty, compact, and convex, so its image under $\theta$ is a compact interval:
\[ \Theta_m(p) = [L_m(p), U_m(p)]~, \]
where
\begin{align}
\label{eq:sharp-lower-primal} L_m(p) & = \min_{q \in \mathcal Q_m(p)}a' q~, \\
\label{eq:sharp-upper-primal} U_m(p) & = \max_{q \in \mathcal Q_m(p)}a' q~.
\end{align}
These are linear programs, and both optima are attained. Thus, for every $p \in [0, 1]^{K_p}$,
\begin{equation} \label{eq:sharp-set-domain}
\Theta_m(p) =
\begin{cases}
[L_m(p), U_m(p)], & p \in \mathbf P_m~, \\
\emptyset, & p \notin \mathbf P_m~.
\end{cases}
\end{equation}

The next theorem shows that $L_m$ and $U_m$ are continuous and piecewise affine functions on $\mathbf P_m$, with $L_m$ convex and $U_m$ concave.
\begin{Theorem} \label{prop:sharp-envelopes}
Suppose $\mathbf P_m \neq \emptyset$. There exist positive integers $K_{L, m}$ and $K_{U, m}$ and affine functions $\ell_{mk}, u_{mj}:\mathbb R^{K_p} \to \mathbb R$ such that, for every $p \in \mathbf P_m$,
\begin{align}
\label{eq:sharp-lower-envelope} L_m(p) & = \max_{1 \leq k \leq K_{L, m}}\ell_{mk}(p)~, \\
\label{eq:sharp-upper-envelope} U_m(p) & = \min_{1 \leq j \leq K_{U, m}}u_{mj}(p)~.
\end{align}
Consequently, $L_m$ is convex, $U_m$ is concave, and both are continuous and piecewise affine on $\mathbf P_m$.
\end{Theorem}

Theorem \ref{prop:sharp-envelopes} establishes the existence of finite affine representations. We call the affine functions in these representations affine pieces. The representations need not be minimal: some pieces may be redundant on $\mathbf P_m$. The comparison procedure in Theorem \ref{prop:comparison-LP} below remains valid with redundant pieces, although removing them can reduce the number of linear programs to be solved.

Computing such a representation requires determining a finite collection of affine pieces whose envelope equals the relevant endpoint at every $p \in \mathbf P_m$. This can be substantially more computationally demanding than solving the endpoint program at a specified $p$. For example, consider model $A$ in the binary-treatment, binary-instrument special case of Example \ref{ex:setup-iv}. For this model, \citet{boushehrian2026fundamental} establish that the number of affine pieces required to represent each sharp ATE endpoint grows exponentially with $|\mathcal Y|$.
Theorem \ref{prop:comparison-LP} expresses the maximal tightenings in terms of linear programs requiring complete affine representations of $L_B$ and $U_B$, but no such representations of $L_A$ and $U_A$, which can require substantially more pieces. Complete affine representations of $L_B$ and $U_B$ can be obtained using methods for parametric linear programming, including polyhedral enumeration.

Fixing such affine representations, we use the right-hand sides of \eqref{eq:sharp-lower-envelope} and \eqref{eq:sharp-upper-envelope} to define $L_m(p)$ and $U_m(p)$ for every $p \in \mathbb R^{K_p}$. These functions provide the endpoints of the identified set when $p \in \mathbf P_m$. For $p \notin \mathbf P_m$, the identified set is empty, even if $L_m(p) \leq U_m(p)$.
Moreover, different affine representations that agree on $\mathbf P_m$ may differ outside it.

We now use special cases of Examples \ref{ex:setup-iv} and \ref{ex:setup-data-combination} to illustrate two potential consequences of treating $[L_m(p), U_m(p)]$ as an identified set outside $\mathbf P_m$: an additional restriction can appear to widen the bounds, or can appear to tighten them even though the stronger model is incompatible with the data. Both examples emphasize the importance of considering identifying power only over the common domain.
Theorem \ref{prop:comparison-LP} below enforces this restriction without requiring an explicit inequality description of that domain.

\begin{example}[Binary IV model, Example \ref{ex:setup-iv}]
We now specialize to binary $Y, D, Z$, with model $A$ imposing instrument exogeneity, while model $B$ additionally imposes instrument monotonicity, $D(1) \geq D(0)$. Figure \ref{fig:iv-domain} considers the ATE and PNS. For $p \in \mathbf P_B$, the identified sets for ATE coincide \citep{balke1997bounds}, while monotonicity can tighten the identified set for PNS \citep{kamat2019identifying}. For the plotted $p \in \mathbf P_A \setminus \mathbf P_B$, the interval $[L_B(p), U_B(p)]$ remains nonempty: imposing monotonicity appears to widen the ATE bounds in panel (a) and, over part of the range, tighten the PNS bounds in panel (b). In both cases, however, $\Theta_B(p) = \emptyset$.

\begin{figure}[htbp]
\centering
\caption{Bound formulas and model compatibility}
\includegraphics[width=\textwidth]{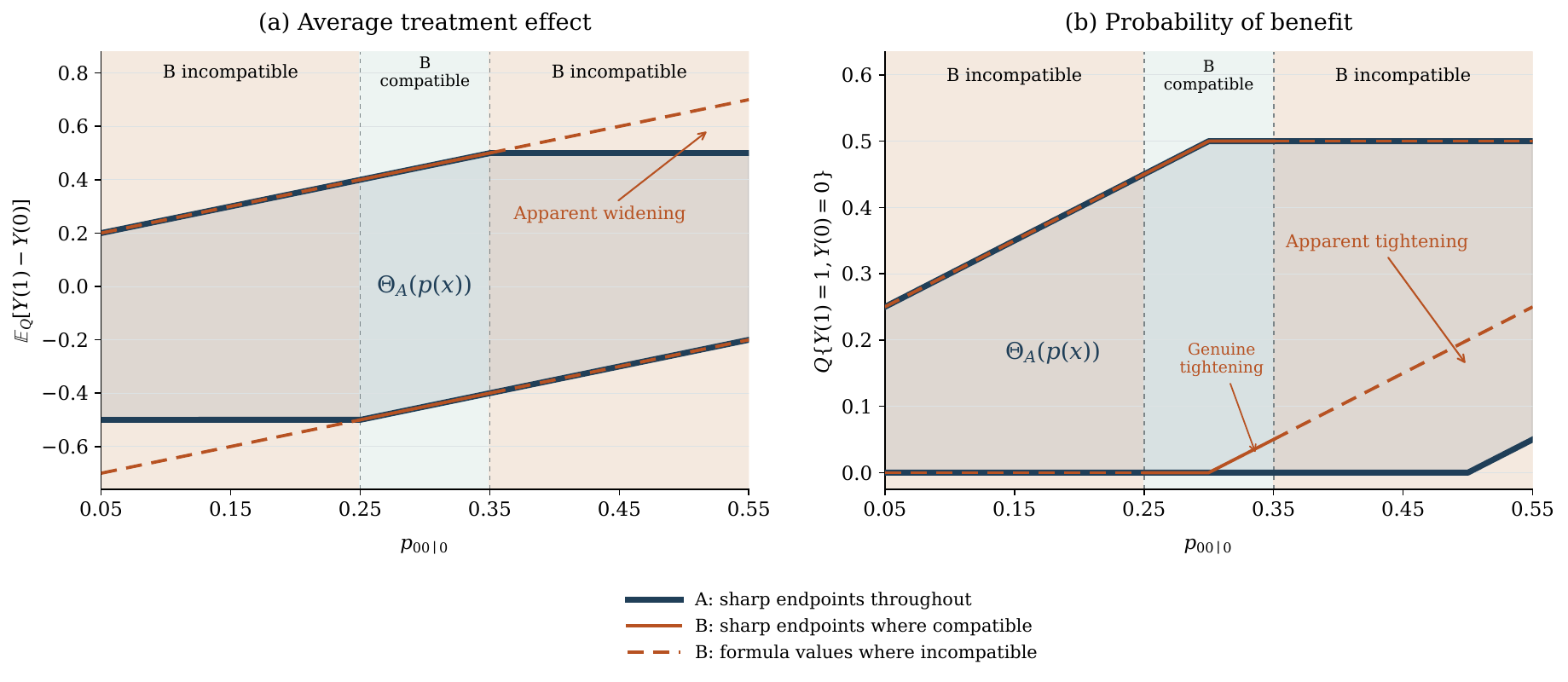}
\label{fig:iv-domain}
\vspace{0.5em}
\begin{minipage}{\textwidth}
\footnotesize
\textit{Notes:} Appendix \ref{app:iv-domain-illustration} specifies how $p$ varies with $p_{00 \mid 0}$ and documents the plotted expressions.
All plotted $p$ belong to $\mathbf P_A$, and $p \in \mathbf P_B$ if and only if $p_{00 \mid 0} \in [0.25, 0.35]$. Dark curves show the endpoints of $\Theta_A(p)$. Orange curves show $L_B(p)$ and $U_B(p)$, solid for $p \in \mathbf P_B$ and dashed otherwise, where $\Theta_B(p) = \emptyset$.
\end{minipage}
\end{figure}    

Panel (b) also distinguishes equality of identified sets at a particular $p$ from absence of identifying power. Along the plotted family, the identified sets coincide for $p_{00 \mid 0} \in [0.25, 0.30]$, but monotonicity tightens the lower bound for $p_{00 \mid 0} \in (0.30, 0.35]$. All these distributions belong to $\mathbf P_B$. Thus, finding no tightening at a simulated distribution or at the empirical distribution of a particular data set does not establish equality of the identified sets throughout $\mathbf P_B$. Instead, establishing the equality requires a comparison over the entire common domain.
\end{example}

\begin{example}[Randomized trial and observational data, Example \ref{ex:setup-data-combination}]
Consider a randomized trial with perfect compliance in population $0$ and an observational study in population $1$, with binary outcome and treatment and binary randomized assignment in the trial. Figure \ref{fig:tv-pns-domain} considers PNS holding $p$ fixed and varying the restriction $d_{\mathrm{TV}}(q_0, q_1) \leq \eta$, with smaller $\eta$ corresponding to a stronger restriction. Reducing $\eta$ from $0.20$ to $0.10$ tightens the identified set from $[0, 0.50]$ to $[0.10, 0.40]$. For $\eta < 0.10$, $\Theta_\eta(p) = \emptyset$, yet $[L_\eta(p), U_\eta(p)]$ continues to narrow, reaching $[0.20, 0.30]$ at $\eta = 0$. Thus, further strengthening the restriction appears to increase identifying power even though the model can no longer rationalize $p$.

\begin{figure}[htbp]
\centering
\caption{Data combination and model compatibility}
\includegraphics[width=0.9\textwidth]{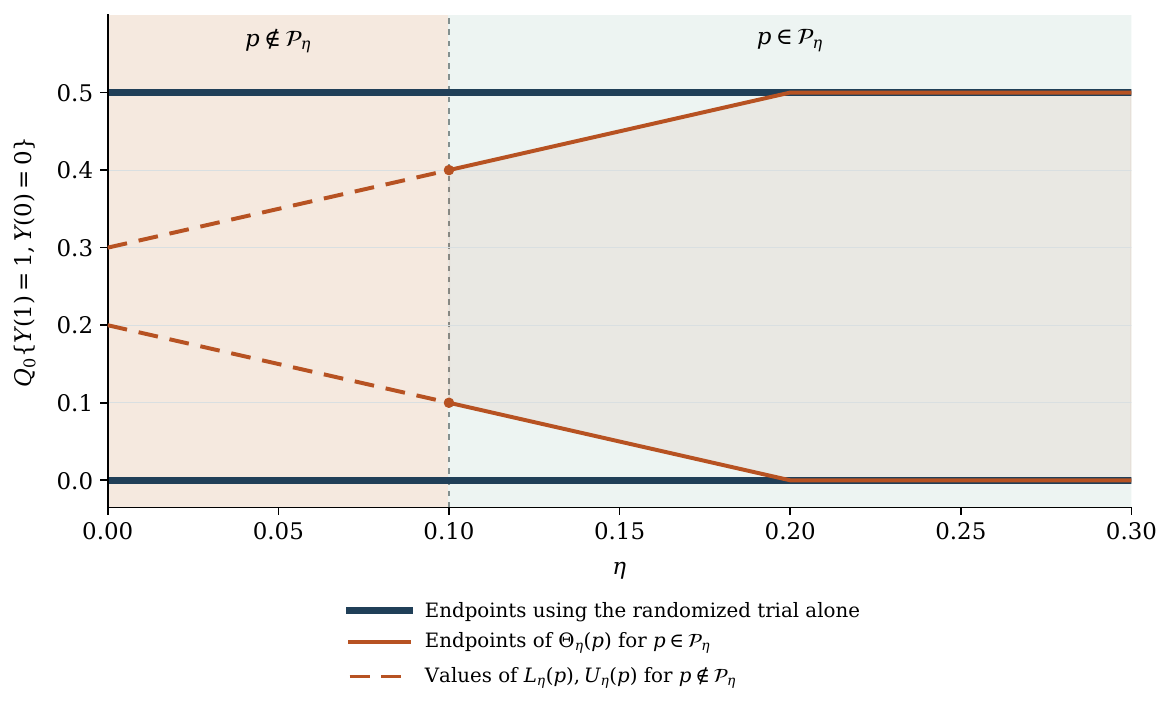}
\label{fig:tv-pns-domain}
\vspace{0.5em}
\begin{minipage}{\textwidth}
\footnotesize
\textit{Notes:} The fixed probabilities and plotted expressions are given in Appendix \ref{app:tv-pns-domain}. Here $p \in \mathbf P_\eta$ if and only if $\eta \geq 0.10$. Dark curves show the endpoints of $\Theta_\eta(p) = [0, 0.50]$ at $\eta = 1$, the identified set using the trial alone. Orange curves show $L_\eta(p)$ and $U_\eta(p)$, solid for $p \in \mathbf P_\eta$ and dashed otherwise, where $\Theta_\eta(p) = \emptyset$.
\end{minipage}
\end{figure}

At $\eta = 0$, the plotted expressions coincide with the PNS bound formulas in \citet[equation (24)]{TianPearl2000}. The probabilities used here violate a testable restriction they derive in their equation (22), since the observational probability is $P_1 \{Y = 1, D = 1\} = 0.60$, whereas the trial identifies $Q_0 \{Y(1) = 1\} = P_0 \{Y = 1 \mid D = 1\} = 0.50$. Nevertheless, the bound formulas evaluate to the nonempty interval $[0.20, 0.30]$. The example illustrates why the model's testable restrictions must be checked even when the bound formulas yield a nonempty interval.
\end{example}

\section{Quantifying Identifying Power} \label{sec:compare-general}

We now provide a computational procedure to characterize the identifying power of additional restrictions, allowing the comparison to hold specific features of the observable distribution fixed. Throughout this section, we consider  models satisfying $\mathbf Q_B \subseteq \mathbf Q_A$ and assume that $\mathbf P_B \ne \emptyset$. For every $p \in \mathbf P_B$, both models can rationalize $p$, and it follows from \eqref{eq:setup-subset} that
\[
L_A(p) \leq L_B(p) \leq U_B(p) \leq U_A(p) \qquad \text{for every } p\in\mathbf P_B~.
\]
We first consider the linear parameter $\theta(q)=a'q$.

To study how the identifying power of the additional restrictions varies with particular features of $p$, let $h:\mathbb R^{K_p} \to \mathbb R^{K_h}$ be a specified affine map. For $t \in h(\mathbf P_B)$, define
\[ \mathbf P_B(t) = \{p \in \mathbf P_B: h(p) = t\}~. \]

We first consider the maximal increase in the lower endpoint, the maximal decrease in the upper endpoint, and the maximal reduction in the width of the identified set at feature value $t$, given by
\begin{align}
\label{eq:general-DL} D_L(t) & = \max_{p \in \mathbf P_B(t)} \{L_B(p) - L_A(p)\}~, \\
\label{eq:general-DU} D_U(t) & = \max_{p \in \mathbf P_B(t)} \{U_A(p) - U_B(p)\}~, \\
\label{eq:general-Wstar} \overline W(t) & = \max_{p\in\mathbf P_B(t)} W(p)~,
\end{align}
where
\[
W(p) = [U_A(p)-L_A(p)]-[U_B(p)-L_B(p)]~.
\]
By construction, $D_L(t)$, $D_U(t)$, and $\overline W(t)$ are nonnegative. Since $t \in h(\mathbf P_B)$ and $h$ is affine, $\mathbf P_B(t)$ is a nonempty compact polyhedron. The maxima in \eqref{eq:general-DL}--\eqref{eq:general-Wstar} are therefore attained by continuity of $L_m(p)$ and $U_m(p)$, $m \in \{A,B\}$ (Theorem \ref{prop:sharp-envelopes}).

More generally, consider the range of reductions in the width of the identified set holding $h(p)=t$ fixed,
\[
\mathcal W(t) = \{W(p): p\in\mathbf P_B(t)\}~.
\]
For a given $h$, we refer to the correspondence $t\mapsto\mathcal W(t)$ as the \emph{identifying power profile} of the additional restrictions imposed by model $B$ relative to model $A$, as measured by the reduction in the width of the identified set.  Analogously, we define identifying power profiles for the increase in the lower endpoint and the decrease in the upper endpoint.  By definition, $\overline W(t)=\max\mathcal W(t)$.  We characterize $\min\mathcal W(t)$ in Remark \ref{rem:minimum-tightening}.

The unrestricted comparison is the special case $h(p)\equiv 0$ and $t=0$, for which $\mathbf P_B(t)=\mathbf P_B$.  In this case, we denote the corresponding maxima by $D_L$, $D_U$, and $\overline W$.  At the other extreme, taking $h$ to be the identity map, we obtain the pointwise tightenings at each $p\in\mathbf P_B$,
\[
D_L(p)=L_B(p)-L_A(p), \qquad D_U(p)=U_A(p)-U_B(p)~,
\]
with $\mathcal W(p)=\{W(p)\}$ and $\overline W(p)=W(p)$.

The additional restrictions strictly tighten the identified set at some $p \in \mathbf P_B(t)$ if and only if
\[ D_L(t) > 0 \quad\text{or}\quad D_U(t) > 0~, \]
or, equivalently, $\overline W(t) > 0$. Thus, $D_L(t) = D_U(t) = 0$ means that $\Theta_B(p) = \Theta_A(p)$ for every $p \in \mathbf P_B(t)$. The restrictions have identifying power for $\theta$ on the full common domain $\mathbf P_B$ if and only if $\overline W(t) > 0$ for some $t \in h(\mathbf P_B)$. Note that $\max\{D_L(t), D_U(t)\} \leq \overline W(t) \leq D_L(t) + D_U(t)$, with equality in the upper bound if and only if the maximal improvements at the two endpoints are attained at a common value of $p$. The objective functions in \eqref{eq:general-DL}--\eqref{eq:general-Wstar} are differences of convex functions:
\[ L_B - L_A, \qquad (-U_B) - (-U_A), \qquad (L_B - U_B) - (L_A - U_A)~. \]
They therefore need not be convex or concave, and maximizing them over $\mathbf P_B(t)$ is generally a nonconvex optimization problem.

In low-dimensional problems, such as the IV analysis of \citet{balke1997bounds} with binary $Y$, $D$, and $Z$, expressions for the endpoints of the identified sets can be compared directly using the restrictions defining $\mathbf P_B$. Doing so becomes cumbersome when the endpoint representations contain many affine pieces. For example, consider the relative treatment effect $Q \{Y(1) > Y(0)\} - Q \{Y(1) < Y(0)\}$ in Example \ref{ex:setup-iv}, with binary $D, Z$ and six ordered outcome values. As reported in our companion paper \cite{bai2026instrument}, the minimal affine representations on each model's domain contain $2{,}638$ pieces per endpoint under exogeneity and $15$ under exogeneity and instrument monotonicity.

The main insight that leads to our main result below is the following: The maximization problems in \eqref{eq:general-DL}--\eqref{eq:general-Wstar} can be solved using a finite collection of linear programs based on affine representations of $L_B$ and $U_B$. These programs require neither affine representations of $L_A$ and $U_A$ nor an explicit inequality characterization of $\mathbf P_B$. Two observations make this reduction possible.

First, the domain restriction can be imposed through feasibility:
\[ p \in \mathbf P_B(t) \quad \Longleftrightarrow \quad p \in [0, 1]^{K_p}\ \text{and there exists }q^B \in \mathbf Q_B \text{ such that }Mq^B = p, ~ h(p) = t~. \]
Including $q^B$ among the optimization variables therefore imposes $p \in \mathbf P_B(t)$ without requiring an explicit inequality characterization of $\mathbf P_B(t)$.

Second, $L_A(p)$ and $U_A(p)$ can be evaluated by optimizing directly over $q^A \in \mathcal Q_A(p)$. For a fixed $p \in \mathbf P_B(t)$,
\[ -L_A(p) = \max_{q^A \in \mathcal Q_A(p)}(-a' q^A), \qquad U_A(p) = \max_{q^A \in \mathcal Q_A(p)}a' q^A~. \]
In this way, we can evaluate \(L_A(p)\) and \(U_A(p)\) without having to derive their affine representations. Using these maximizations together with the affine representations of \(L_B\) and \(U_B\), we can compute each of the three maximal tightenings by solving a finite collection of linear programs.

Formally, let $\{\ell_{Bk}\}_{k = 1}^{K_{L, B}}$ and $\{u_{Bj}\}_{j = 1}^{K_{U, B}}$ be affine pieces representing $L_B$ and $U_B$ on $\mathbf P_B$, as in Theorem \ref{prop:sharp-envelopes}. For $t \in h(\mathbf P_B)$, define the feasible set
\[ \mathcal F(t) = \left \{ (p, q^A, q^B):
\begin{array}{l}
p \in [0, 1]^{K_p}, \quad h(p) = t, \\
q^A \in \mathbf Q_A, \quad q^B \in \mathbf Q_B, \\
Mq^A = Mq^B = p
\end{array} \right \}~. \]
For each lower piece $k$ and upper piece $j$, define
\begin{align}
\label{eq:comparison-lower-piece} d_{L, k}(t) & = \max_{(p, q^A, q^B) \in \mathcal F(t)} \{\ell_{Bk}(p) - a' q^A\}~, \\
\label{eq:comparison-upper-piece} d_{U, j}(t) & = \max_{(p, q^A, q^B) \in \mathcal F(t)} \{a' q^A - u_{Bj}(p)\}~.
\end{align}
For fixed $p$, the first program chooses $q^A$ with $a' q^A = L_A(p)$, while the second chooses $q^A$ with $a' q^A = U_A(p)$. In both programs, requiring $q^B \in \mathbf Q_B$ and $Mq^B = p$ ensures that $p$ can be rationalized by model $B$; together with $h(p) = t$, this restricts $p$ to $\mathbf P_B(t)$.

For the width comparison, introduce two vectors of latent probabilities and define
\[ \mathcal F_W(t) = \left \{ (p, q_L^A, q_U^A, q^B):
\begin{array}{l}
p \in [0, 1]^{K_p}, \quad h(p) = t, \\
q_L^A, q_U^A \in \mathbf Q_A, \quad q^B \in \mathbf Q_B, \\
Mq_L^A = Mq_U^A = Mq^B = p
\end{array} \right \}~. \]
For each pair $(k, j)$, define
\begin{equation} \label{eq:comparison-width-pair}
w_{kj}(t) = \max_{(p, q_L^A, q_U^A, q^B) \in \mathcal F_W(t)} \{a' q_U^A - a' q_L^A + \ell_{Bk}(p) - u_{Bj}(p)\}~.
\end{equation}
The vectors $q_L^A$ and $q_U^A$ may differ, since attaining $L_A(p)$ and $U_A(p)$ can require different latent distributions consistent with the same $p$. Importantly, every program in \eqref{eq:comparison-lower-piece}--\eqref{eq:comparison-width-pair} is a linear program.

\begin{Theorem}[Comparison by linear programming] \label{prop:comparison-LP}
Suppose that $\mathbf Q_B \subseteq \mathbf Q_A$, $\mathbf P_B \neq \emptyset$, and $h$ is affine. For every $t \in h(\mathbf P_B)$,
\begin{align}
\label{eq:comparison-DL} D_L(t) & = \max_{1 \leq k \leq K_{L, B}}d_{L, k}(t)~, \\
\label{eq:comparison-DU} D_U(t) & = \max_{1 \leq j \leq K_{U, B}}d_{U, j}(t)~, \\
\label{eq:comparison-W} \overline W(t) & = \max_{\substack{1 \leq k \leq K_{L, B}\\ 1 \leq j \leq K_{U, B}}} w_{kj}(t)~.
\end{align}
All the linear programs are feasible and attain finite optima.
\end{Theorem}

Given complete affine representations of $L_B$ and $U_B$, Theorem \ref{prop:comparison-LP} shows that $D_L(t)$, $D_U(t)$, and $\overline W(t)$ can be computed by solving $K_{L, B}$, $K_{U, B}$, and $K_{L, B}K_{U, B}$ linear programs. Only the affine representations of $L_B$ and $U_B$ are required; neither affine representations of $L_A$ and $U_A$ nor an explicit inequality description of $\mathbf P_B(t)$ is needed. Avoiding an explicit domain description can itself be useful: for example, for model $A$ in the binary-treatment, binary-instrument special case of Example \ref{ex:setup-iv}, \citet{boushehrian2026fundamental} establish that the number of linear inequalities required to characterize model compatibility grows exponentially with $|\mathcal Y|$.

These programs determine the maximal tightening over all $p \in \mathbf P_B(t)$, so that $D_L(t) = D_U(t) = 0$ establishes that the identified sets coincide for all $p \in \mathbf P_B(t)$. The next theorem uses the linear-programming representation to establish that $D_L(t)$, $D_U(t)$, and $\overline W(t)$ are continuous and piecewise affine in the observable feature value $t$.

\begin{Theorem}[Regularity of maximal tightening] \label{prop:profile-regularity}
Under the assumptions of Theorem \ref{prop:comparison-LP}, the functions $D_L(t)$, $D_U(t)$, and $\overline W(t)$ are continuous and piecewise affine on the compact polyhedron $h(\mathbf P_B)$.
\end{Theorem}
Thus, profiling by an affine observable feature preserves continuity and piecewise affine structure, even though the functions maximized in \eqref{eq:general-DL}--\eqref{eq:general-Wstar} need not be convex or concave.  Consequently, if $\overline W(t) > 0$, then $\overline W(t') > 0$ for all $t' \in h(\mathbf P_B)$ sufficiently close to $t$.

\begin{remark}[Minimum tightening and identifying power profiles]\label{rem:minimum-tightening}
The maximal width reduction $\overline W(t)$ measures how much the restrictions can tighten the identified set at some $p \in \mathbf P_B(t)$. To measure the improvement guaranteed at every such distribution, define
\[
\underline W(t) = \min_{p\in\mathbf P_B(t)} W(p).
\]
Since $\mathbf P_B(t)$ is compact and convex and $W$ is continuous on $\mathbf P_B(t)$ by Theorem \ref{prop:sharp-envelopes}, we have
\[
\mathcal W(t) = [\underline W(t),\overline W(t)].
\]
By the same argument, the ranges of the increase in the lower endpoint and the decrease in the upper endpoint are also compact intervals.

Let $\{\ell_{Ak}\}_{k=1}^{K_{L,A}}$ and $\{u_{Aj}\}_{j=1}^{K_{U,A}}$ be affine pieces representing $L_A$ and $U_A$ on $\mathbf P_A$, as in Theorem \ref{prop:sharp-envelopes}.  By an argument analogous to that used to establish Theorem \ref{prop:comparison-LP}, we have
\[ \underline W(t) = \min_{\substack{1 \leq k \leq K_{L,A}\\ 1 \leq j \leq K_{U,A}}} \min_{\substack{p \in \mathbf P_B(t)\\ q_L^B,q_U^B \in \mathcal Q_B(p)}} \left\{ u_{Aj}(p) - \ell_{Ak}(p) - a'q_U^B + a'q_L^B \right\}~. \]
Thus, the minimum width reduction can be computed by solving $K_{L,A}K_{U,A}$ linear programs. In this case, the calculation requires affine representations of the sharp bounds only under the weaker model.  An analogous argument shows that the minimum increase in the lower endpoint and the minimum decrease in the upper endpoint over $\mathbf P_B(t)$ can be computed by solving $K_{L,A}$ and $K_{U,A}$ linear programs. The argument used to establish Theorem \ref{prop:profile-regularity} further implies that all three minima are continuous and piecewise affine on $h(\mathbf P_B)$.
\end{remark}

\begin{remark}[Identifying power for a specified conclusion]
Motivated by the work of \citet*{MachadoShaikhVytlacil2019} on identification of the sign of the ATE, we consider whether, for a given $c$, model $B$ can identify that $\theta(q) > c$ when model $A$ cannot. This is possible if and only if there exists $p \in \mathbf P_B$ such that $L_A(p) \leq c < L_B(p)$. Since $L_B(p) \leq U_A(p)$, any such $p$ satisfies $c \in [L_A(p), U_A(p)] = \Theta_A(p)$. Thus, we need only add the equality $a'q^A = c$ to each linear program in \eqref{eq:comparison-lower-piece} and check whether any has a strictly positive optimal value. The same procedure applies when restricting attention to $p \in \mathbf P_B(t)$ for a specified value of $t$.
\end{remark}

\subsection{Incorporating covariates} \label{subsec:covariates}

Throughout this subsection, let $X$ take values in a finite set $\mathcal X$. We first illustrate how to incorporate covariates in Example \ref{ex:setup-iv} using the parameterization in Section~4.1 of \citet{bai2026inference}. In this example, $P$ denotes the distribution of $(Y, D, Z, X)$ and $Q$ the distribution of $(X, R)$. We replace instrument exogeneity, $R \indep Z$, by conditional instrument exogeneity, $R \indep Z \mid X$, and assume $P \{Z = z, X = x\} > 0$ for every $(z, x) \in \mathcal Z \times \mathcal X$.

Let $\pi_x = P \{X = x\}$ and define
\[ \tilde p_{ydx \mid z} = \pi_x P \{Y = y, D = d \mid Z = z, X = x\}~, \qquad q_{x, r} = Q \{X = x, R = r\}~. \]
Consistency and conditional instrument exogeneity imply
\[ \tilde p_{ydx \mid z} = \sum_{r \in \mathcal R} I \{y(d) = y, \ d(z) = d\} q_{x, r}~. \]
Let $\tilde p$ collect the quantities $\tilde p_{ydx \mid z}$ and let $q$ collect $q_{x, r}$ over $x \in \mathcal X$ and $r \in \mathcal R$. These equations give $\widetilde M q = \tilde p$ for a known matrix $\widetilde M$ that does not depend on $\tilde p$. For specified sets $\mathcal R_m(x) \subseteq \mathcal R$, define
\[ \mathbf Q_m = \left \{ q \geq 0: \sum_{x, r} q_{x, r} = 1, \quad q_{x, r} = 0 \text{ whenever } r \notin \mathcal R_m(x) \right \}~. \]
If $\mathcal R_B(x) \subseteq \mathcal R_A(x)$ for every $x$, then $\mathbf Q_B \subseteq \mathbf Q_A$.

For a specified function $g:\mathcal X \times \mathcal R \to \mathbb R$, the parameter
\[ \theta(q) = \mathbb E_Q[g(X, R)] = \sum_{x \in \mathcal X} \sum_{r \in \mathcal R} g(x, r) q_{x, r} \]
is linear in $q$ with fixed coefficients. For example, $g(x, r) = y(1) - y(0)$ gives the ATE for binary treatment, while $g(x, r) = y(\delta(x))$ gives the average potential outcome under a specified treatment rule $\delta:\mathcal X \to \mathcal D$.

For any $z \in \mathcal Z$,
\[ \pi_x = \sum_{r \in \mathcal R} q_{x, r} = \sum_{y, d} \tilde p_{ydx \mid z}~, \]
so the covariate probabilities are linear functions of both $q$ and $\tilde p$. We define $\mathcal F(t)$ and $\mathcal F_W(t)$ using $\widetilde M$ and $\tilde p$ in place of $M$ and $p$. The feature map $h$ likewise acts on $\tilde p$. To require $\pi_x > 0$ for every $x \in \mathcal X$ while preserving compactness of these feasible sets, we either fix the $\pi_x$ at specified positive values through $h$ or impose $\pi_x \geq \zeta$ for every $x \in \mathcal X$ in both models, where $\zeta > 0$ is fixed. With either choice, the resulting feasible sets remain compact polyhedra, so that Theorem \ref{prop:comparison-LP} applies provided they are nonempty.

For $\pi_x > 0$, the mean conditional on the observed covariate value $X = x$ can be written as
\[ \mathbb E_Q[g(X, R) \mid X = x] = \frac{\sum_{r \in \mathcal R} g(x, r) q_{x, r}}{\pi_x}~. \]
This is a linear-fractional parameter with an identified denominator. If $h$ fixes $\pi_x$ at a specified positive value, the parameter is linear in $q$ with fixed coefficients. If instead $\pi_x$ varies subject to a fixed positive lower bound, the parameter falls within the case considered in Section \ref{subsec:linear-fractional}.

In Example \ref{ex:setup-data-combination}, we impose the total variation bound $\eta$ conditional on $X = x$ for every $x \in \mathcal X$. Let $Q_s$ now denote the distribution of $(X, R)$ in population $s$. Suppose that $R \indep Z \mid X$ in population $0$ and that $P_0 \{Z = z, X = x\} > 0$ and $P_1 \{X = x\} > 0$ for every $(z, x) \in \{0, 1\} \times \mathcal X$. Let $\pi_x = P_0 \{X = x\}$ and define
\begin{align*}
\tilde p_{0, y \mid d, x} & = \pi_x P_0 \{Y = y \mid D = d, X = x\} \\
\tilde p_{1, yd, x} & = \pi_x P_1 \{Y = y, D = d \mid X = x\} \\
\tilde q_{s, x, r} & = \pi_x Q_s \{R = r \mid X = x\}~, \qquad s \in \{0, 1\}~.
\end{align*}
Collecting these probabilities into vectors for each $s$ and $x$, we have $M_s \tilde q_{s, x} = \tilde p_{s, x}$, with $M_s$ as in Example \ref{ex:setup-data-combination}, and $\mathbf 1' \tilde q_{0, x} = \mathbf 1' \tilde q_{1, x} = \pi_x$. Under this parameterization, the conditional total variation restrictions are equivalent to
\[ \frac{1}{2} \sum_{r \in \mathcal R} |\tilde q_{0, x, r} - \tilde q_{1, x, r}| \leq \eta \pi_x~, \qquad x \in \mathcal X~. \]
Since $\pi_x$ is linear in the reparameterized probabilities, these restrictions can again be expressed as linear inequalities using auxiliary variables. As above, we either fix the $\pi_x$ at positive values or bound them away from zero. At $\eta = 0$, the conditional total variation restrictions correspond to the external validity assumption of \citet{sakaguchi2026identification}.

\subsection{Linear-fractional parameters} \label{subsec:linear-fractional}

The characterization by finitely many linear programs in Theorem \ref{prop:comparison-LP} extends to linear-fractional parameters,
\[ \theta(q) = \frac{a' q}{b' q}, \]
when the denominator is identified under the weaker model. Suppose that there is an affine function $\rho$ such that
\[ b' q = \rho(p) \qquad \text{for every }p \in \mathbf P_B \text{ and }q \in \mathcal Q_A(p). \]
By nesting, the same equality holds for $q \in \mathcal Q_B(p)$. Fix $\varepsilon > 0$ and define
\[ \mathbf P_{B, \varepsilon} = \{p \in \mathbf P_B:\rho(p) \geq \varepsilon\}, \qquad \mathbf P_{B, \varepsilon}(t) = \{p \in \mathbf P_{B, \varepsilon}:h(p) = t\}. \]
Assume that $\mathbf P_{B, \varepsilon} \neq \emptyset$. For $t \in h(\mathbf P_{B, \varepsilon})$, let $\mathcal F_\varepsilon(t)$ and $\mathcal F_{W, \varepsilon}(t)$ be obtained from $\mathcal F(t)$ and $\mathcal F_W(t)$ by adding the affine restriction $\rho(p) \geq \varepsilon$. At every $p \in \mathbf P_{B, \varepsilon}$, all $q \in \mathcal Q_A(p)$ and hence all $q \in \mathcal Q_B(p)$ already satisfy $b' q \geq \varepsilon$. The original models, numerator functions $L_m, U_m$, and their affine representations are therefore retained.

For $p \in \mathbf P_{B, \varepsilon}$ and $m \in \{A, B\}$, let $[L_m(p), U_m(p)]$ denote the identified set for the numerator $a' q$ under model $m$. Since the denominator equals $\rho(p) > 0$ under both models, the identified set for the ratio is
\[ \Theta_m^{\mathrm{rat}}(p) = \left [ \frac{L_m(p)}{\rho(p)}, \frac{U_m(p)}{\rho(p)} \right ] . \]
Consequently, at any such $p$, model $B$ tightens the identified set for the ratio if and only if it tightens the identified set for the numerator. Each endpoint improvement and the reduction in width are divided by $\rho(p)$.

Let $D_L^{\mathrm{rat}}(t)$, $D_U^{\mathrm{rat}}(t)$, and $\overline W^{\mathrm{rat}}(t)$ denote the maximal lower-bound, upper-bound, and width tightenings for the ratio, defined as in \eqref{eq:general-DL}--\eqref{eq:general-Wstar}, with maximization over $\mathbf P_{B, \varepsilon}(t)$.
\begin{Theorem}[Comparison with an identified denominator] \label{prop:ratio-comparison}
Suppose that $\mathbf Q_B \subseteq \mathbf Q_A$, $h$ and $\rho$ are affine, and $b' q = \rho(p)$ for every $p \in \mathbf P_B$ and $q \in \mathcal Q_A(p)$. Let $\varepsilon > 0$ satisfy $\mathbf P_{B, \varepsilon} \neq \emptyset$. For every $t \in h(\mathbf P_{B, \varepsilon})$,
\begin{align}
\label{eq:ratio-comparison-lower} D_L^{\mathrm{rat}}(t) & = \max_k \max_{(p, q^A, q^B) \in \mathcal F_\varepsilon(t)} \frac{\ell_{Bk}(p) - a' q^A}{\rho(p)}, \\
\label{eq:ratio-comparison-upper} D_U^{\mathrm{rat}}(t) & = \max_j \max_{(p, q^A, q^B) \in \mathcal F_\varepsilon(t)} \frac{a' q^A - u_{Bj}(p)}{\rho(p)}, \\
\label{eq:ratio-comparison-width} \overline W^{\mathrm{rat}}(t) & = \max_{k, j} \max_{(p, q_L^A, q_U^A, q^B) \in \mathcal F_{W, \varepsilon}(t)} \frac{ a' q_U^A - a' q_L^A + \ell_{Bk}(p) - u_{Bj}(p) }{\rho(p)}.
\end{align}
Here $k$ and $j$ range over the lower and upper numerator pieces. Each inner maximum is finite and attained, and each inner optimization can be transformed into a linear program.
\end{Theorem}

As in the case of linear parameters, computing the three maximal tightenings in
\eqref{eq:ratio-comparison-lower}--\eqref{eq:ratio-comparison-width}
requires affine representations only of the sharp bounds on the
numerator under model $B$, together with the restrictions defining
$\mathbf Q_A$ and $\mathbf Q_B$. The characterization of minimum tightening in Remark \ref{rem:minimum-tightening} extends analogously to linear-fractional parameters satisfying the conditions of Theorem \ref{prop:ratio-comparison}. In this case, the calculation requires affine representations of the numerator functions $L_A$ and $U_A$. Each resulting linear-fractional program can be transformed into a linear program using the Charnes–Cooper transformation described in the proof of Theorem \ref{prop:ratio-comparison}.

For example, in the randomized-trial and observational-data setting of Example \ref{ex:setup-data-combination}, consider
\[ Q_0 \{Y(1) = 1 \mid Y(0) = 0\} = \frac{Q_0 \{Y(1) = 1, Y(0) = 0\}} {Q_0 \{Y(0) = 0\}}. \]
The trial identifies the denominator as $\rho(p) = p_{0, 0 \mid 0}$. Comparing two total-variation restrictions while maintaining $p_{0, 0 \mid 0} \geq \varepsilon$ therefore falls within the identified-denominator case. The numerator is PNS. Since the denominator is identified and positive, model $B$ strictly tightens the identified set for persuasion at a given $p$ if and only if it strictly tightens the identified set for PNS at that $p$.
If $h$ fixes $\rho(p) = v > 0$, the minimum and maximum improvements in each endpoint and the minimum and maximum reductions in width for persuasion equal the corresponding quantities for PNS divided by $v$.  For fixed $v$, all six extrema are therefore continuous and piecewise affine in any remaining affine feature values.  If the denominator varies, the distributions attaining these extrema can differ between the two parameters, because each PNS improvement is divided by the denominator at the distribution where it occurs.  In this case, although the extrema can still be computed by solving a finite collection of linear programs at each given value of the observable features, they need not be piecewise affine in these features, as illustrated by the minimum width reduction for persuasion in Section \ref{sec:data-combination-power}.

\section{Identifying Power of Instrument Monotonicity} \label{sec:iv-identifying-power}

We apply Theorem \ref{prop:comparison-LP} to the special case of the instrumental-variable model in Example \ref{ex:setup-iv}, with binary treatment $D$ and instrument $Z$. Model $A$ maintains instrument exogeneity, while model $B$ adds instrument monotonicity, $D(1) \geq D(0)$.  We first recover the known result that instrument monotonicity has no identifying power for the average treatment effect.  We then show that instrument monotonicity has identifying power for the relative treatment effect whenever the outcome takes at least three ordered values.  In doing so, we illustrate how computing maximal tightenings for different numbers of outcome values and different compliance-group shares can suggest general conjectures that can subsequently be proved analytically.

\paragraph{Average treatment effect.}
For binary outcomes, $\mathcal Y = \{0, 1\}$, and the ATE parameter $\theta(q) = \mathbb E_Q[Y(1) - Y(0)]$, the linear programs in Theorem \ref{prop:comparison-LP} show that $D_L = D_U = \overline W = 0$. Thus, instrument monotonicity has no identifying power for the ATE: $\Theta_A(p) = \Theta_B(p)$ for every $p \in \mathbf P_B$. This recovers the binary-outcome result of \citet{balke1997bounds} and is a special case of \citet{bai2026identifying}, who establish that generalized monotonicity has no identifying power beyond instrument exogeneity for average potential outcomes and average treatment effects with multivalued outcomes, treatments, and instruments. This example also illustrates the computational advantage of requiring expressions for the sharp bounds only under the stronger model. For an outcome taking $K$ distinct values, \citet{boushehrian2026fundamental} show that the number of affine functions required to represent each sharp bound on the ATE under model $A$ on $\mathbf P_A$ is $5 \cdot 4^{K-1} - 2^{K+2} + 4$. Under model $B$, each sharp bound is a single affine function of the observable probabilities \citep{bai2026identifying}. Thus, for any given $K$, Theorem \ref{prop:comparison-LP} allows us to establish the absence of identifying power by solving just two linear programs, without deriving expressions for either sharp bound under model $A$.

\paragraph{Relative treatment effect.}
We next consider an outcome with $K$ ordered values, $\mathcal Y = \{0, \ldots, K - 1\}$, and the RTE parameter $\theta(q) = Q \{Y(1) > Y(0)\} - Q \{Y(1) < Y(0)\}$. For binary outcomes, this parameter equals the ATE and instrument monotonicity has no identifying power. When $|\mathcal Y| \geq 3$, the RTE depends on the joint distribution of the potential outcomes and monotonicity can tighten its identified set.
  
Table \ref{tab:rte-complexity-power} reports the maximal increase in the lower endpoint, decrease in the upper endpoint, and reduction in the width of the RTE identified set from imposing instrument monotonicity, together with the number of affine pieces required to represent each endpoint under models $A$ and $B$. The number of affine pieces required under model $A$ grows rapidly with $K$: at $K=8$, each endpoint requires $27{,}918$ pieces on $\mathbf P_A$, compared with $28$ under model $B$ on $\mathbf P_B$. Theorem \ref{prop:comparison-LP} requires only the latter representations.

\begin{table}[tbp]
\centering
\caption{Affine representations and maximal identifying power for the RTE.}
\label{tab:rte-complexity-power}
\begin{tabular}{crrccc}
\toprule
$K$ & Pieces for $A$ & Pieces for $B$ & $D_{L, K}$ & $D_{U, K}$ & $\overline W_K$\\
\midrule
$2$ & $8$ & $1$ & $0$ & $0$ & $0$\\
$3$ & $36$ & $3$ & $1/3$ & $1/3$ & $2/5$\\
$4$ & $174$ & $6$ & $2/3$ & $2/3$ & $2/3$\\
$5$ & $718$ & $10$ & $2/3$ & $2/3$ & $2/3$\\
$6$ & $2{,}638$ & $15$ & $2/3$ & $2/3$ & $2/3$\\
$7$ & $8{,}878$ & $21$ & $2/3$ & $2/3$ & $4/5$\\
$8$ & $27{,}918$& $28$ & $2/3$ & $2/3$ & $4/5$\\
\bottomrule
\end{tabular}

\medskip
\begin{minipage}{\textwidth}
\small
\emph{Notes:} Piece counts are per endpoint in cardinality-minimal affine representations on each model's own domain, $\mathbf P_A$ or $\mathbf P_B$, with $K = | \mathcal{Y}|.$ The lower and upper counts coincide. Each tightening is maximized separately over $p \in \mathbf P_B$, so that the three maxima need not be attained at the same $p$. $D_{U, K}$ is the nonnegative decrease in the upper endpoint.
\end{minipage}
\end{table}

For $K = 3, 7, 8$, maximal width reduction exceeds both maximal endpoint improvements. Consequently, both endpoints strictly tighten at any distribution attaining maximal width reduction, although the separate endpoint maxima need not be attained there.

The computations through $K = 8$ suggest that $D_{L, K} = D_{U, K} = 2/3$ for every $K \geq 4$ and $\overline W_K = 4/5$ for every $K \geq 7$. Our companion paper \cite{bai2026instrument} proves both conclusions.

We next investigate how maximal endpoint improvement depends on the always-taker and never-taker probabilities by holding both probabilities fixed in the linear programs. Define the observable probabilities
\[ \alpha = P \{D = 1 \mid Z = 0\}, \qquad \nu = P \{D = 0 \mid Z = 1\}. \]
Under model $B$, these are the always-taker and never-taker shares, and $1 - \alpha - \nu$ is the complier share. Using the affine feature map $h(p) = (\alpha, \nu)$, write $D_{L, K}(\alpha, \nu)$ and $D_{U, K}(\alpha, \nu)$ for the maximal endpoint improvements at these feature values. For the computed outcome cardinalities and share pairs, the two maximal endpoint improvements coincide and appear proportional to the smallest compliance-group share. These calculations suggest the formula
\[ D_{L, K}(\alpha, \nu) = D_{U, K}(\alpha, \nu) = c_K\min\{\alpha, \nu, 1 - \alpha - \nu\}, \qquad c_K =
\begin{cases}
0, & K = 2, \\
1, & K = 3, \\
2, & K \geq 4.
\end{cases} \]
Our companion paper \cite{bai2026instrument} proves this formula for every finite $K \geq 2$ and every $\alpha, \nu \geq 0$ with $\alpha + \nu \leq 1$. Thus, each endpoint improvement is bounded by $c_K$ times the smallest compliance-group share. If any of the three shares is zero, both maximal endpoint improvements are zero, so the identified sets coincide for every $p\in\mathbf P_B$ with these shares.

\begin{figure}[tbp]
\centering
\caption{Profiling the identifying power of instrument monotonicity for the relative treatment effect}
\includegraphics[width=\textwidth]{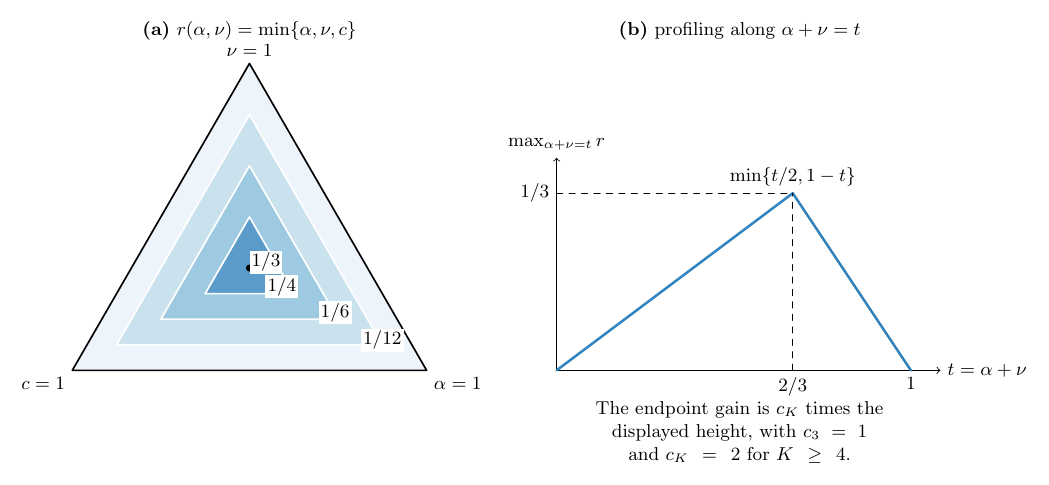}
\label{fig:rte-joint-profile}
\begin{minipage}{\textwidth}
\small
\emph{Notes:} The left panel displays contours of $r(\alpha, \nu) = \min\{\alpha, \nu, c\}$ on the simplex $\alpha + \nu + c = 1$, where $c = 1 - \alpha - \nu$. The right panel shows its maximum subject to $\alpha + \nu = t$, given by $f(t) = \min\{t/2, 1 - t\}$. Each maximal endpoint improvement equals $c_K$ times the displayed value. These are maxima over compatible observable distributions with the specified feature values, rather than improvements at every such distribution.
\end{minipage}
\end{figure}

This two-dimensional formula also determines the maximal endpoint improvements when only the sum $t = \alpha + \nu$ is fixed. Maximizing over the allocations between always-takers and never-takers gives
\[ \begin{aligned}
D_{L, K}(t) = D_{U, K}(t) & = c_K\max_{\substack{\alpha, \nu \geq 0\\\alpha + \nu = t}} \min\{\alpha, \nu, 1 - t\} \\
& = c_K f(t), \qquad f(t) = \min\{t/2, 1 - t\}, \qquad t \in [0, 1].
\end{aligned} \]
The maximum is attained by the balanced allocation $\alpha = \nu = t/2$. Figure \ref{fig:rte-joint-profile} illustrates this maximization.

\paragraph{Conditional instrument exogeneity.}
We now replace instrument exogeneity by $R\indep Z \mid X$, where $X$ is an observed covariate taking values in a finite set $\mathcal X$, as in Section \ref{subsec:covariates}. We maintain positive instrument-assignment probabilities within each group and fix $\pi_x = P \{X = x\} > 0$. Model $A$ leaves treatment response unrestricted within each group, while model $B$ adds $D(1) \geq D(0)$. There are no restrictions linking response distributions across values of $X$. The target remains the population RTE,
\[ \theta(q) = \sum_{x \in \mathcal X}\pi_x \left [ Q \{Y(1) > Y(0) \mid X = x\} - Q \{Y(1) < Y(0) \mid X = x\} \right ] . \]

\begin{figure}[tbp]
\centering
\caption{How the allocation of noncompliance across observed groups affects identifying power under conditional instrument exogeneity.}
\includegraphics[width=\textwidth]{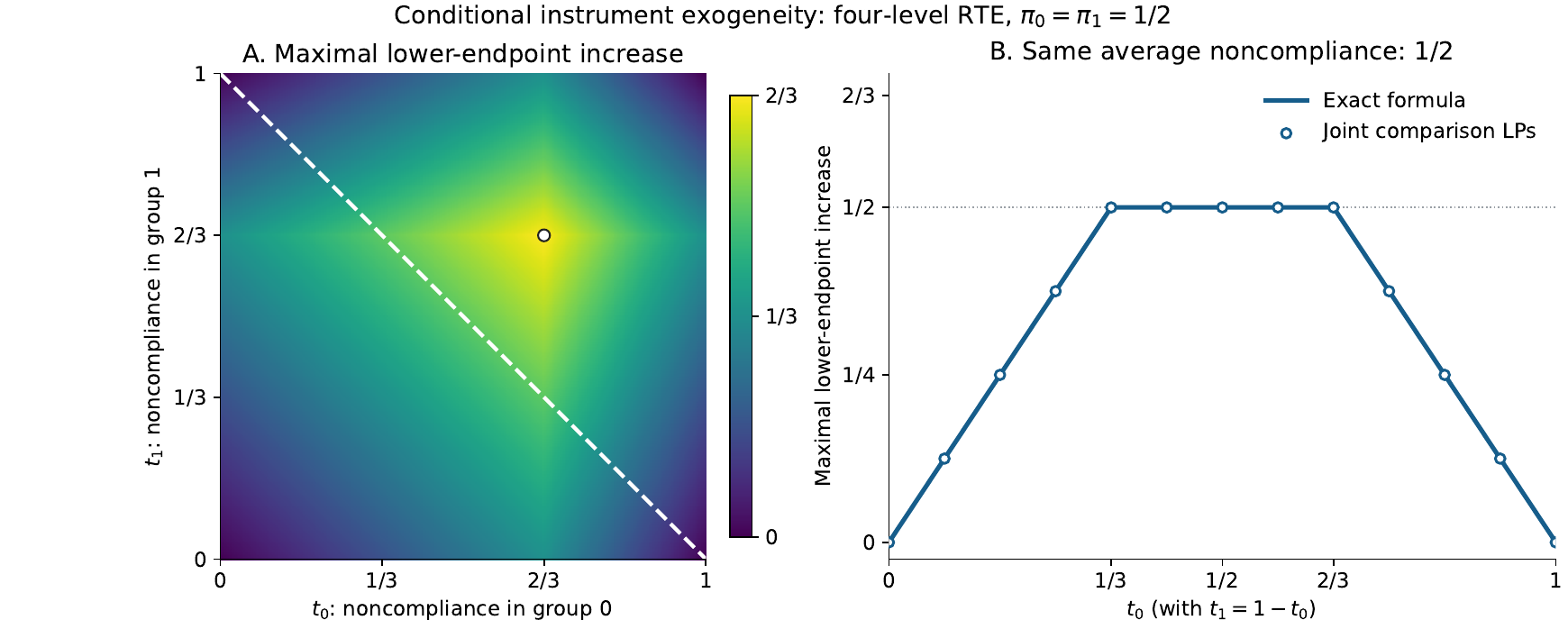}
\label{fig:rte-conditional-profile}
\begin{minipage}{\textwidth}
\small
\emph{Notes:} The outcome has four ordered values, $X$ is binary, and $\pi_0 = \pi_1 = 1/2$. The target is the population RTE. The left panel displays the maximal lower-endpoint increase $f(t_0) + f(t_1)$. The dashed line holds average noncompliance at $1/2$; the right panel displays the same maximum along this line. The curve gives the exact formula, and circles in the right panel are values obtained from the linear programs in \eqref{eq:comparison-lower-piece}. The maximal upper-endpoint decrease is the same at each $(t_0,t_1)$.
\end{minipage}
\end{figure}

For each group, define
\[ t_x = P \{D = 0 \mid Z = 1, X = x\} + P \{D = 1 \mid Z = 0, X = x\}, \]
and let $\mathbf t = (t_x)_{x \in \mathcal X}$. Since the covariate probabilities are fixed, these features are affine functions of the weighted conditional probabilities introduced in Section \ref{subsec:covariates}. In these programs, the feature map fixes both the covariate probabilities at their specified positive values and the within-group features $\mathbf t$.  Figure \ref{fig:rte-conditional-profile} takes binary $X$, $\pi_0 = \pi_1 = 1/2$, and $K = 4$. Solving the lower-endpoint programs in \eqref{eq:comparison-lower-piece} at selected values of $(t_0, t_1)$ gives the computed values shown in Figure \ref{fig:rte-conditional-profile}. These calculations suggest that maximal endpoint improvement is the population-weighted sum of the corresponding within-group maxima. We show that this relationship holds for any finite $\mathcal X$, fixed positive covariate probabilities, and finite $K$:
\[ D_{L, K}(\mathbf t) = D_{U, K}(\mathbf t) = c_K\sum_{x \in \mathcal X}\pi_x f(t_x). \]
To see this, note that feasibility across values of $X$ is separate, so the endpoints of the population identified set are the weighted sums of the conditional endpoints. Maximizing an endpoint improvement while holding $\mathbf t$ fixed likewise separates across groups. Applying the preceding formula for maximal endpoint improvement within each group therefore gives the displayed formula.

The maximal improvement depends on how noncompliance is distributed across observed groups, even when its population-weighted average is fixed. In the setting of Figure \ref{fig:rte-conditional-profile}, let $\mathbf t = (s, 1 - s)$ for $s \in [0, 1]$, so that average noncompliance is fixed at $1/2$. We then have
\[ D_{L, 4}(\mathbf t) = D_{U, 4}(\mathbf t) = \min \left \{ \frac{3 s}{2}, \frac{1}{2}, \frac{3 (1 - s)}{2} \right \}~. \]
Thus, at the same average noncompliance value, maximal endpoint improvement ranges from zero to $1/2$ as its allocation across observed groups changes.

\section{Data Combination Across Populations} \label{sec:data-combination-power}

We next apply the results to Example \ref{ex:setup-data-combination}, with a randomized trial in population $0$ and an observational study in population $1$. For each $\eta \in [0, 1)$, we take $\mathbf Q_A = \mathbf Q_1$ and $\mathbf Q_B = \mathbf Q_\eta$: model $A$ imposes no restriction linking $q_0$ and $q_1$, while model $B$ imposes $d_{\mathrm{TV}}(q_0, q_1) \leq \eta$. We consider PNS and the persuasion rate in population $0$ as our target parameters.

We analyze how the identifying power of the restriction $d_{\mathrm{TV}}(q_0, q_1) \leq \eta$ varies with $\eta$ when holding fixed the ATE in the trial population. For $d \in \{0, 1\}$, let $\mu_d = p_{0, 1 \mid d}$ denote the mean outcome in treatment arm $d$ of the trial population. Under random assignment and perfect compliance, the ATE in the trial population is given by the affine function $h(p) = \mu_1 - \mu_0$. For illustration, we fix $t = 1/4$, so that, for each value of $\eta$, the maximizations are over
\[ \mathbf P_B(1/4) = \{p \in \mathbf P_B: \mu_1 - \mu_0 = 1/4\}~. \]
In what follows, we suppress the dependence of the maximal tightenings on $t$ and make explicit their dependence on $\eta$.

The trial identifies the persuasion denominator as $\rho(p) = 1 - \mu_0$. Since $\mu_1 - \mu_0 = 1/4$, we have $\rho(p) \geq 1/4$, so Theorem \ref{prop:ratio-comparison} applies without an additional denominator restriction. At each $p$, the endpoint improvements and width reduction for persuasion equal those for PNS divided by $\rho(p)$. Because this denominator varies with $p$, the distributions maximizing width reduction can differ between the two parameters.

Using Theorems \ref{prop:comparison-LP} and \ref{prop:ratio-comparison}, we compute the maximal tightenings for both parameters at each $\eta \in \{0, 1/40, \ldots, 39/40, 1\}$. Although we compute the maximal width reduction separately from the maximal endpoint improvements, we find that, for every value of $\eta$ on the grid and for both parameters, the maximal width reduction equals the larger of the two maximal endpoint improvements. The maximal endpoint improvements appear to be piecewise affine functions of $\eta$, with the exception of the maximal lower-endpoint improvement for persuasion, which appears to equal the positive part of a ratio of two affine functions of $\eta$. Finally, the calculations suggest that the maximal lower-endpoint improvement overtakes the maximal upper-endpoint improvement at $\eta = 1/2$ for PNS and at some $\eta$ between $13/40$ and $14/40$ for persuasion.

Motivated by these conjectures, we establish analytically the following formulas for every $\eta \in [0, 1]$. For PNS, with $x_+ = \max\{x, 0\}$, we obtain
\begin{align*}
D_L(\eta) & = \frac{(3 - 4 \eta)_+}{8}~, & D_U(\eta) & = \min \left \{ \frac{3}{8}, \frac{(5 - 8 \eta)_+}{8} \right \} \\
\overline W(\eta) & = \max\{D_L(\eta), D_U(\eta)\}~.
\end{align*}
For persuasion,
\begin{align*}
D_L^{\mathrm{rat}}(\eta) & = \frac{(3 - 4 \eta)_+}{5 - 4 \eta}~, & D_U^{\mathrm{rat}}(\eta) & = \min \left \{ \frac{3}{5}, \frac{(5 - 8 \eta)_+}{5} \right \} \\
\overline W^{\mathrm{rat}}(\eta) & = \max\{D_L^{\mathrm{rat}}(\eta), D_U^{\mathrm{rat}}(\eta)\}~.
\end{align*}
To establish these formulas, for each $\eta$ we first derive upper bounds on the respective improvements that hold for every $p \in \mathbf P_B(1/4)$ and then, for each bound, construct a $p \in \mathbf P_B(1/4)$ attaining it. The derivations are available from the authors upon request.

These formulas imply that no lower-endpoint improvement is possible for $\eta \geq 3/4$ and no upper-endpoint improvement is possible for $\eta \geq 5/8$. In particular, for $\eta \geq 3/4$, the total-variation restriction has no identifying power for either PNS or persuasion among compatible distributions with trial ATE $1/4$.

\begin{figure}[htbp]
\centering
\caption{Maximal tightening from a total-variation restriction: PNS (left) and persuasion (right)} \label{fig:data-combination-tightening}
\includegraphics[width=\textwidth]{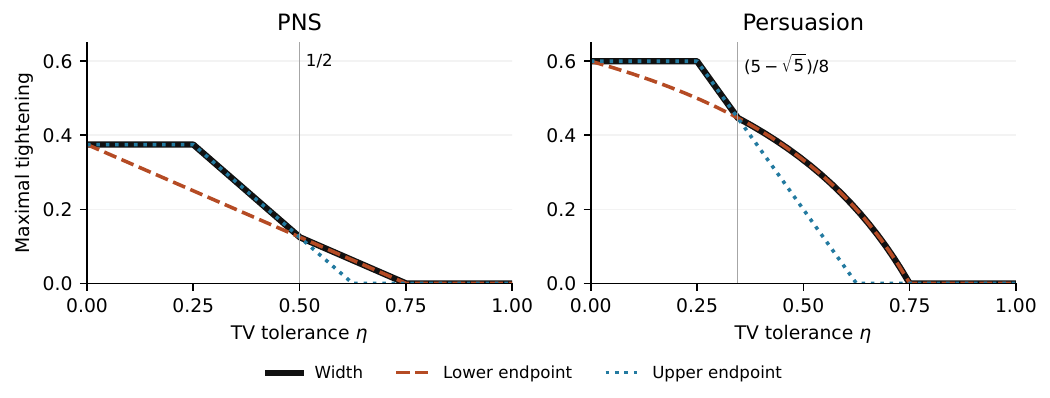}
\begin{minipage}{\textwidth}
\small
\emph{Notes:} Each population has eight response types, and no outcome monotonicity restriction is imposed. For each $\eta \in [0, 1]$, the comparison ranges over all distributions rationalized by model $B$ with ATE in the trial population (population $0$) equal to $1/4$. Dashed curves show the maximal increase in the lower endpoint, dotted curves the maximal decrease in the upper endpoint, and solid curves the maximal reduction in width. Vertical lines mark the switches in which endpoint determines maximal width reduction.
\end{minipage}
\end{figure}

Figure \ref{fig:data-combination-tightening} displays these functions. For PNS, maximal width reduction equals the maximal upper-endpoint improvement until $\eta = 1/2$ and the maximal lower-endpoint improvement thereafter. For persuasion, this switch occurs earlier, at $\eta = (5 - \sqrt{5})/8$. Moreover, for
\[ \frac{5 - \sqrt{5}}{8} < \eta < \frac{1}{2}~, \]
no single observable distribution simultaneously maximizes the width reduction for both parameters. For example, at $\eta = 2/5$, maximal PNS width reduction is $9/40$, attained at an observable distribution with $\rho(p) = 5/8$. At that distribution, persuasion width reduction is $9/25$. The maximal persuasion width reduction is $7/17$, attained at a distribution with $\rho(p) = 17/40$. A distribution maximizing width reduction for PNS therefore need not maximize width reduction for persuasion.

\paragraph{Minimum tightening.}
For each $\eta \in [0, 1]$, when we fix only the trial ATE at $1/4$, the minimum width reduction is zero for both parameters. To see this, take $q_0 = q_1$ with $\mu_0 = 0$ and $\mu_1 = 1/4$. The trial alone then point identifies both parameters. Thus, at this feature value, the identifying power profiles for PNS and persuasion give the intervals $[0, \overline W(\eta)]$ and $[0, \overline W^{\mathrm{rat}}(\eta)]$, respectively. We now also fix the difference between the observational outcome mean and the treated outcome mean in the trial. Define
\[ r(p) = p_{1, 10} + p_{1, 11} - p_{0, 1 \mid 1} = P_1 \{Y = 1\} - P_0 \{Y = 1 \mid D = 1\}~, \]
and take
\[ h(p) = \big ( \mu_1 - \mu_0, \ r(p) \big )~, \qquad t = \left ( \frac{1}{4}, \kappa \right )~, \]
where $\kappa \in (0, 3/8]$. Thus, imposing $h(p) = t$ fixes the trial ATE at $1/4$ and requires the observational outcome mean to exceed the treated outcome mean in the trial by $\kappa$.

To interpret $\kappa$, suppose initially that $\eta = 0$. The gains in the mean outcome under observational assignment relative to treating everyone and treating no one satisfy
\begin{align*}
\kappa & = \mathbb E_{Q_0}[(1 - D^{\mathrm{obs}})(Y(0) - Y(1))] \leq Q_0 \{Y(1) < Y(0)\} \\
1/4 + \kappa & = \mathbb E_{Q_0}[D^{\mathrm{obs}}(Y(1) - Y(0))] \leq Q_0 \{Y(1) > Y(0)\}~.
\end{align*}
Thus, $\kappa > 0$ implies that the average treatment effect is negative among those with $D^{\mathrm{obs}} = 0$ and positive among those with $D^{\mathrm{obs}} = 1$. Moreover, the second inequality implies that combining the two data sources improves the lower bound on PNS by at least $\kappa$. It is therefore natural to ask how large $\eta$ can be while still guaranteeing a strict improvement in this bound.

Adding the two inequalities gives $1/4 + 2 \kappa \leq 1$, so that $\kappa \leq 3/8$. This upper bound is attained when $5/8$ of the population benefit from treatment, the remaining $3/8$ are harmed by treatment, and individuals receive treatment under observational assignment if and only if they benefit from it. Thus, for every $\kappa \in (0, 3/8]$, the set $\mathbf P_B(t)$ is nonempty for every $\eta \in [0, 1]$.


Write $\underline W(\eta, \kappa)$ and $\underline W^{\mathrm{rat}}(\eta, \kappa)$ for the minimum width reductions for PNS and persuasion over $\mathbf P_B(t)$. For $p \in \mathbf P_B(t)$, we have $L_A(p) = 1/4$ and $U_A(p) = \min\{\mu_1, 1 - \mu_0\}$. The argument of Theorem \ref{prop:comparison-LP}, as described in Remark \ref{rem:minimum-tightening}, therefore computes minimum width reduction for PNS using two linear programs. The corresponding persuasion calculation uses the same change of variables as Theorem \ref{prop:ratio-comparison}. The denominator $\rho(p) = 1 - \mu_0$ can vary over $\mathbf P_B(t)$.

We compute both minima for each pair $(\eta, \kappa)$ on the grid
\[ \{0, 1/40, \ldots, 39/40, 1\} \times \{1/40, 2/40, \ldots, 15/40\}~. \]
The calculations suggest that both minima depend on $\eta$ and $\kappa$ only through the difference $\kappa - \eta$. For example, at both $(\eta, \kappa) = (1/8, 1/4)$ and $(\eta, \kappa) = (1/4, 3/8)$, the computed minimum width reductions are $1/8$ for PNS and $1/7$ for persuasion. At every grid point with $\eta \geq \kappa$, both minima are zero. At every grid point with $\eta < \kappa$, the minimum for PNS equals $\kappa - \eta$. At each such point, the distribution $p$ we obtain by minimizing the width reduction for persuasion also attains the minimum for PNS and satisfies $\rho(p) = 1 - (\kappa - \eta)$.

These calculations suggest the following formulas, which we establish analytically for every $\eta \in [0, 1]$ and $\kappa \in (0, 3/8]$:
\[ \underline W(\eta, \kappa) = (\kappa - \eta)_+~, \qquad \underline W^{\mathrm{rat}}(\eta, \kappa) = \frac{(\kappa - \eta)_+}{1 - (\kappa - \eta)_+}~. \]
Both minima are attained. Thus, the total-variation restriction strictly tightens both identified sets at every $p \in \mathbf P_B(t)$ if and only if $\eta < \kappa$.

To establish these formulas, for each $(\eta, \kappa)$, we first derive lower bounds on the two width reductions that hold for every $p \in \mathbf P_B(t)$. We then construct a single $p \in \mathbf P_B(t)$ attaining both bounds, thereby also establishing that $\mathbf P_B(t)$ is nonempty. The derivations are available from the authors upon request.

\bibliography{LP_Compare}

@book{boyd2004convex,
  title = {Convex {{Optimization}}},
  author = {Boyd, Stephen P. and Vandenberghe, Lieven},
  year = 2004,
  month = mar,
  publisher = {Cambridge University Press},
  isbn = {978-0-521-83378-3}
}

@book{bertsimas1997introduction,
  title = {Introduction to {{Linear Optimization}}},
  author = {Bertsimas, Dimitris and Tsitsiklis, John N},
  year = 1997,
  volume = {6},
  publisher = {Athena Scientific Belmont, MA}
}

@article{Pearl1999,
  author  = {Pearl, Judea},
  title   = {Probabilities of Causation: Three Counterfactual Interpretations and Their Identification},
  journal = {Synthese},
  year    = {1999},
  volume  = {121},
  number  = {1--2},
  pages   = {93--149}
}

@article{TianPearl2000,
  author  = {Tian, Jin and Pearl, Judea},
  title   = {Probabilities of Causation: Bounds and Identification},
  journal = {Annals of Mathematics and Artificial Intelligence},
  year    = {2000},
  volume  = {28},
  number  = {1--4},
  pages   = {287--313},
  doi     = {10.1023/A:1018912507879}
}

@article{balke1997bounds,
	title = {Bounds on treatment effects from studies with imperfect compliance},
	volume = {92},
	number = {439},
	journal = {Journal of the American Statistical Association},
	author = {Balke, Alexander and Pearl, Judea},
	year = {1997},
	pages = {1171--1176}
}

@article{bai2026identifying,
  title = {On the {{Identifying Power}} of {{Generalized Monotonicity}} for {{Average Treatment Effects}}},
  author = {Bai, Yuehao and Huang, Shunzhuang and Moon, Sarah and Shaikh, Azeem M. and Vytlacil, Edward J.},
  year = 2026,
  month = apr,
  journal = {Journal of the American Statistical Association},
  pages = {1--8},
  doi = {10.1080/01621459.2026.2620141},
  publisher = {Taylor \& Francis},
  issn = {0162-1459}
}

@article{christensen2023counterfactual,
  author  = {Christensen, Timothy and Connault, Benjamin},
  title   = {Counterfactual Sensitivity and Robustness},
  journal = {Econometrica},
  year    = {2023},
  volume  = {91},
  number  = {1},
  pages   = {263--298},
  doi     = {10.3982/ECTA17232}
}

@inproceedings{boushehrian2026fundamental,
  title     = {Fundamental Limits and Optimal Methods for Sharp
               Analytical Causal Bounds in Instrumental Variable Models},
  author    = {Boushehrian, Arefe and Badri, Mohammad Reza and
               Akbari, Sina and Kiyavash, Negar},
  booktitle = {Proceedings of the 42nd Conference on
               Uncertainty in Artificial Intelligence},
  editor    = {Perkovi{\'c}, Emilija and Malinsky, Daniel},
  series    = {Proceedings of Machine Learning Research},
  volume    = {337},
  pages     = {689--744},
  year      = {2026},
  publisher = {PMLR},
  url       = {https://proceedings.mlr.press/v337/boushehrian26a.html}
}

@article{JunLee2023,
  author  = {Jun, Sung Jae and Lee, Sokbae},
  title   = {Identifying the Effect of Persuasion},
  journal = {Journal of Political Economy},
  year    = {2023},
  volume  = {131},
  number  = {8},
  pages   = {2032--2058},
  doi     = {10.1086/724114}
}

@article{kamat2019identifying,
  author  = {Kamat, Vishal},
  title   = {On the Identifying Content of Instrument Monotonicity},
  journal = {The Econometrics Journal},
  year    = {2026},
  volume  = {29},
  number  = {2},
  pages   = {277--289},
  doi     = {10.1093/ectj/utaf025}
}

@inproceedings{LiPearl2023,
  author    = {Li, Ang and Pearl, Judea},
  title     = {Probabilities of Causation: Role of Observational Data},
  booktitle = {Proceedings of the 26th International Conference
               on Artificial Intelligence and Statistics},
  editor    = {Ruiz, Francisco and Dy, Jennifer and
               van de Meent, Jan-Willem},
  series    = {Proceedings of Machine Learning Research},
  volume    = {206},
  pages     = {10012--10027},
  year      = {2023},
  publisher = {PMLR},
  url       = {https://proceedings.mlr.press/v206/li23d.html}
}

@article{MachadoShaikhVytlacil2019,
  author  = {Machado, Cecilia and Shaikh, Azeem M. and Vytlacil, Edward J.},
  title   = {Instrumental Variables and the Sign of the Average Treatment Effect},
  journal = {Journal of Econometrics},
  year    = {2019},
  volume  = {212},
  number  = {2},
  pages   = {522--555},
  doi     = {10.1016/j.jeconom.2018.04.007}
}

@misc{sakaguchi2026identification,
  author = {Sakaguchi, Shosei},
  title = {The Identification Power of Combining Experimental
           and Observational Data for Distributional Treatment
           Effect Parameters},
  year = {2026},
  note = {arXiv:2508.12206v7},
  doi = {10.48550/arXiv.2508.12206},
  url = {https://arxiv.org/abs/2508.12206v7}
}

@misc{bai2026inference,
  title = {Inference for {{Treatment Effects Conditional}} on {{Generalized Principal Strata}} Using {{Instrumental Variables}}},
  author = {Bai, Yuehao and Huang, Shunzhuang and Moon, Sarah and Santos, Andres and Shaikh, Azeem M. and Vytlacil, Edward J.},
  year = 2026,
  month = sep,
  howpublished = {arXiv preprint arXiv:2411.05220},
  primaryclass = {econ.EM},
  publisher = {arXiv},
  archiveprefix = {arXiv},
  url = {https://arxiv.org/abs/2411.05220}
}

@misc{bai2026instrument,
  author       = {Bai, Yuehao and Huang, Shunzhuang and Shaikh, Azeem M. and Vytlacil, Edward J.},
  title        = {Instrument Monotonicity and the Joint Identification of Benefit
and Harm with Ordinal Outcomes},
  year         = {2026},
  howpublished = {working paper}
}

@article{LuZhangDing2020,
  author  = {Lu, Jiannan and Zhang, Yunshu and Ding, Peng},
  title   = {Sharp Bounds on the Relative Treatment Effect for Ordinal Outcomes},
  journal = {Biometrics},
  volume  = {76},
  number  = {2},
  pages   = {664--669},
  year    = {2020},
  doi     = {10.1111/biom.13148}
}

@article{CharnesCooper1962,
  author  = {Charnes, Abraham and Cooper, William W.},
  title   = {Programming with Linear Fractional Functionals},
  journal = {Naval Research Logistics Quarterly},
  year    = {1962},
  volume  = {9},
  number  = {3-4},
  pages   = {181--186},
  doi     = {10.1002/nav.3800090303}
}

@article{FrangakisRubin2002,
	title = {Principal stratification in causal inference},
	volume = {58},
	number = {1},
	journal = {Biometrics},
	author = {Frangakis, Constantine E and Rubin, Donald B},
	year = {2002},
	pages = {21--29}
}

@article{heckman2018unordered,
  author  = {Heckman, James J. and Pinto, Rodrigo},
  title   = {Unordered Monotonicity},
  journal = {Econometrica},
  year    = {2018},
  volume  = {86},
  number  = {1},
  pages   = {1--35},
  doi     = {10.3982/ECTA13777}
}

\begin{appendices}

\section{Proofs} \label{app:proofs}

\subsection{Proof of Theorem \ref{prop:sharp-envelopes}}

Define the set of jointly attainable pairs $(p, s)$ under model $m$ as
\[ \mathcal H_m = \left \{ (p, s) \in [0, 1]^{K_p} \times \mathbb R: Mq = p, \ a' q = s \text{ for some }q \in \mathbf Q_m \right \}~, \]
and note that
\[ \mathbf P_m = \{p \in [0, 1]^{K_p}: (p, s) \in \mathcal H_m\text{ for some }s \in \mathbb R\}~, \]
and for every $p \in [0, 1]^{K_p}$,
\[ \Theta_m(p) = \{s \in \mathbb R: (p, s) \in \mathcal H_m\}~. \]
$\mathcal H_m$ is the image of the compact polyhedron $\{q \in \mathbf Q_m:Mq \in [0, 1]^{K_p}\}$ under the linear map $q \mapsto (Mq, a' q)$, and is therefore a compact polyhedron. It is further nonempty because $\mathbf P_m \neq \emptyset$ by assumption. Hence, there exist a positive integer $J$, $c_j \in \mathbb R^{K_p}$, and $\gamma_j, \delta_j \in \mathbb R$, $j = 1, \ldots, J$, such that
\[ \mathcal H_m = \left \{ (p, s) \in \mathbb R^{K_p} \times \mathbb R: c_j' p + \gamma_j s \leq \delta_j, \ j = 1, \ldots, J \right \}~. \]
For $p \in \mathbf P_m$, there exists $s$ such that $(p, s) \in \mathcal H_m$. Therefore, $c_j' p \leq \delta_j$ for every $1 \leq j \leq J$ with $\gamma_j = 0$. Next, we show that $\{1 \leq j \leq J: \gamma_j < 0\} \neq \emptyset$. To that end, recall that $\mathcal H_m$ is nonempty and bounded. Because it is nonempty, there exists $(p^\ast, s^\ast) \in \mathcal H_m$, and if $\{1 \leq j \leq J: \gamma_j < 0\} = \emptyset$, then $(p^\ast, s) \in \mathcal H_m$ for all $s \leq s^\ast$, so that $\mathcal H_m$ is unbounded, a contradiction. Similarly, $\{1 \leq j \leq J: \gamma_j > 0\} \neq \emptyset$. For $p \in \mathbf P_m$, note that $s \in \Theta_m(p)$ if and only if
\[ \max_{j:\gamma_j < 0}\frac{\delta_j - c_j' p}{\gamma_j} \leq s \leq \min_{j:\gamma_j > 0}\frac{\delta_j - c_j' p}{\gamma_j}~. \]
Therefore,
\[ L_m(p) = \max_{j:\gamma_j < 0}\frac{\delta_j - c_j' p}{\gamma_j}, \qquad U_m(p) = \min_{j:\gamma_j > 0}\frac{\delta_j - c_j' p}{\gamma_j}~, \]
so that \eqref{eq:sharp-lower-envelope} and \eqref{eq:sharp-upper-envelope} hold.
$L_m$ is convex because it is the maximum of finitely many affine functions, and similarly $U_m$ is concave. Moreover, as the maximum and minimum of finitely many affine functions, both are continuous and piecewise affine. \qed

\subsection{Proof of Theorem \ref{prop:comparison-LP}}

We begin with a few observations. Fix $t \in h(\mathbf P_B)$ and note we can choose $p \in \mathbf P_B(t)$ and $q^B \in \mathcal Q_B(p)$. Because $\mathbf Q_B \subseteq \mathbf Q_A$, we have $q^B \in \mathcal Q_A(p)$, so taking $q^A = q^B$, we see $\mathcal F(t)$ is nonempty. Taking $q_L^A = q_U^A = q^B$ likewise establishes that $\mathcal F_W(t)$ is nonempty. The same argument applies to every $p \in \mathbf P_B(t)$. Conversely, if $(p, q^A, q^B) \in \mathcal F(t)$ or $(p, q_L^A, q_U^A, q^B) \in \mathcal F_W(t)$, then $q^B \in \mathcal Q_B(p)$ and $h(p) = t$, so that $p \in \mathbf P_B(t)$. Therefore,
\begin{align}
\label{eq:W-1} \{p \in [0, 1]^{K_p}: (p, q^A, q^B) \in \mathcal F(t) \text{ for some } q^A, q^B \in [0, 1]^{K_q}\} & = \mathbf P_B(t)~, \\
\label{eq:W-2} \{p \in [0, 1]^{K_p}: (p, q_L^A, q_U^A, q^B) \in \mathcal F_W(t) \text{ for some } q_L^A, q_U^A, q^B \in [0, 1]^{K_q}\} & = \mathbf P_B(t)~.
\end{align}
Both $\mathcal F(t)$ and $\mathcal F_W(t)$ are compact. Because the objectives are affine and hence continuous, the maxima defining $d_{L, k}(t)$, $d_{U, j}(t)$, and $w_{kj}(t)$ are finite and attained for every $k$ and $j$.

To prove \eqref{eq:comparison-DL}, fix $p \in \mathbf P_B(t)$ and a lower piece $1 \leq k \leq K_{L, B}$. Since $\ell_{Bk}(p)$ is fixed, maximizing $\ell_{Bk}(p) - a' q^A$ over $q^A \in \mathcal Q_A(p)$ minimizes $a' q^A$, and the maximum is $\ell_{Bk}(p) - L_A(p)$. The vector $q^B$ imposes no further restriction on $q^A$, since it only needs to rationalize the same $p$ under model $B$. Consequently, by \eqref{eq:W-1},
\[ d_{L, k}(t) = \max_{(p, q^A, q^B) \in \mathcal F(t)} \{\ell_{Bk}(p) - a' q^A\} = \max_{p \in \mathbf P_B(t)} \{\ell_{Bk}(p) - L_A(p)\}~, \]
and hence
\begin{align*}
\max_k d_{L, k}(t) & = \max_k\max_{p \in \mathbf P_B(t)} \{\ell_{Bk}(p) - L_A(p)\} \\
& = \max_{p \in \mathbf P_B(t)} \max_k \{\ell_{Bk}(p) - L_A(p)\} = \max_{p \in \mathbf P_B(t)} \{L_B(p) - L_A(p)\} = D_L(t)~,
\end{align*}
where the third equality follows from $\max_k\ell_{Bk}(p) = L_B(p)$. Therefore, \eqref{eq:comparison-DL} follows. Similarly, we can prove \eqref{eq:comparison-DU}.

Finally, we prove \eqref{eq:comparison-W}. For $p \in \mathbf P_B(t)$, note that
\begin{equation} \label{eq:W-3}
\max_{q_L^A, q_U^A \in \mathcal Q_A(p)} \{a' q_U^A - a' q_L^A\} = \max_{q_U^A \in \mathcal Q_A(p)} a' q_U^A - \min_{q_L^A \in \mathcal Q_A(p)} a' q_L^A = U_A(p) - L_A(p)
\end{equation}
and
\begin{equation} \label{eq:W-4}
\max_{\substack{1 \leq k \leq K_{L, B}\\ 1 \leq j \leq K_{U, B}}} \{\ell_{Bk}(p) - u_{Bj}(p)\} = L_B(p) - U_B(p)~.
\end{equation}
Therefore,
\begin{align*}
\max_{\substack{1 \leq k \leq K_{L, B}\\ 1 \leq j \leq K_{U, B}}} w_{kj}(t) & = \max_{\substack{1 \leq k \leq K_{L, B}\\ 1 \leq j \leq K_{U, B}}} \max_{(p, q_L^A, q_U^A, q^B) \in \mathcal F_W(t)} \{a' q_U^A - a' q_L^A + \ell_{Bk}(p) - u_{Bj}(p)\} \\
& = \max_{\substack{1 \leq k \leq K_{L, B}\\ 1 \leq j \leq K_{U, B}}} \max_{p \in \mathbf P_B(t)} \max_{q_L^A, q_U^A \in \mathcal Q_A(p)} \{a' q_U^A - a' q_L^A + \ell_{Bk}(p) - u_{Bj}(p)\} \\
& = \max_{\substack{1 \leq k \leq K_{L, B}\\ 1 \leq j \leq K_{U, B}}} \max_{p \in \mathbf P_B(t)} \{U_A(p) - L_A(p) + \ell_{Bk}(p) - u_{Bj}(p)\} \\
& = \max_{p \in \mathbf P_B(t)} \max_{\substack{1 \leq k \leq K_{L, B}\\ 1 \leq j \leq K_{U, B}}} \{U_A(p) - L_A(p) + \ell_{Bk}(p) - u_{Bj}(p)\} \\
& = \max_{p \in \mathbf P_B(t)} \{U_A(p) - L_A(p) + L_B(p) - U_B(p)\} \\
& = \overline W(t)~,
\end{align*}
where the first equality follows by definition, the second follows from \eqref{eq:W-2} and the objective not depending on $q^B \in \mathcal Q_B(p)$, the third follows from \eqref{eq:W-3}, and the fifth follows from \eqref{eq:W-4}. \qed

\subsection{Proof of Theorem \ref{prop:profile-regularity}}

Since $\mathbf P_B$ is a nonempty compact polyhedron and $h$ is affine, $h(\mathbf P_B)$ is a nonempty compact polyhedron. Define
\[ \mathcal F_0 = \left \{ (p, q^A, q^B):
\begin{array}{l}
p \in [0, 1]^{K_p}, \\
q^A \in \mathbf Q_A, \quad q^B \in \mathbf Q_B, \\
Mq^A = Mq^B = p
\end{array} \right \}~, \]
so that $\mathcal F(t) = \{(p, q^A, q^B) \in \mathcal F_0: h(p) = t\}$ for every $t \in h(\mathbf P_B)$. The set $\mathcal F_0$ is a compact polyhedron, and, by the argument used to establish \eqref{eq:W-1},
\[ \{p \in [0, 1]^{K_p}: (p, q^A, q^B) \in \mathcal F_0 \text{ for some } q^A, q^B \in [0, 1]^{K_q}\} = \mathbf P_B~. \]
In particular, $\mathcal F_0$ is nonempty because $\mathbf P_B \neq \emptyset$. By \eqref{eq:comparison-lower-piece}, for every lower piece $1 \leq k \leq K_{L, B}$ and every $t \in h(\mathbf P_B)$,
\[ d_{L, k}(t) = \max_{(p, q^A, q^B) \in \mathcal F_0: h(p) = t} \{\ell_{Bk}(p) - a' q^A\}~. \]
By arguments similar to those in the proof of Theorem \ref{prop:sharp-envelopes}, $d_{L, k}$ is the minimum of finitely many affine functions on $h(\mathbf P_B)$, and is therefore concave, continuous, and piecewise affine on $h(\mathbf P_B)$.
Similarly, by \eqref{eq:comparison-upper-piece}, for every upper piece $1 \leq j \leq K_{U, B}$ and every $t \in h(\mathbf P_B)$,
\[ d_{U, j}(t) = \max_{(p, q^A, q^B) \in \mathcal F_0: h(p) = t} \{a' q^A - u_{Bj}(p)\}~, \]
so, by the same arguments, $d_{U, j}$ is concave, continuous, and piecewise affine on $h(\mathbf P_B)$. 

For the programs for widths, define
\[ \mathcal F_{W, 0} = \left \{ (p, q_L^A, q_U^A, q^B):
\begin{array}{l}
p \in [0, 1]^{K_p}, \\
q_L^A, q_U^A \in \mathbf Q_A, \quad q^B \in \mathbf Q_B, \\
Mq_L^A = Mq_U^A = Mq^B = p
\end{array} \right \}~. \]
The set $\mathcal F_{W, 0}$ is a compact polyhedron, and, by the argument used to establish \eqref{eq:W-2},
\[ \{p \in [0, 1]^{K_p}: (p, q_L^A, q_U^A, q^B) \in \mathcal F_{W, 0} \text{ for some } q_L^A, q_U^A, q^B \in [0, 1]^{K_q}\} = \mathbf P_B~. \]
By \eqref{eq:comparison-width-pair}, for every pair $(k, j)$ and every $t \in h(\mathbf P_B)$,
\[ w_{kj}(t) = \max_{(p, q_L^A, q_U^A, q^B) \in \mathcal F_{W, 0}: h(p) = t} \{a' q_U^A - a' q_L^A + \ell_{Bk}(p) - u_{Bj}(p)\}~, \]
so, by the same arguments as for $d_{L, k}$, $w_{kj}$ is concave, continuous, and piecewise affine on $h(\mathbf P_B)$.

By Theorem \ref{prop:comparison-LP}, each of the functions $D_L(t)$, $D_U(t)$, and $\overline W(t)$ is the maximum of finitely many of these functions $d_{L, k}$, $d_{U, j}$, and $w_{kj}$, and is therefore continuous and piecewise affine on $h(\mathbf P_B)$. \qed  

\subsection{Proof of Theorem \ref{prop:ratio-comparison}}

Fix $t \in h(\mathbf P_{B, \varepsilon})$. Since $\mathcal F_\varepsilon(t)$ and $\mathcal F_{W, \varepsilon}(t)$ are obtained from $\mathcal F(t)$ and $\mathcal F_W(t)$ by adding the restriction $\rho(p) \geq \varepsilon$, by the arguments used to establish \eqref{eq:W-1} and \eqref{eq:W-2},
\begin{align}
\label{eq:R-1} \{p \in [0, 1]^{K_p}: (p, q^A, q^B) \in \mathcal F_\varepsilon(t) \text{ for some } q^A, q^B \in [0, 1]^{K_q}\} & = \mathbf P_{B, \varepsilon}(t)~, \\
\label{eq:R-2} \{p \in [0, 1]^{K_p}: (p, q_L^A, q_U^A, q^B) \in \mathcal F_{W, \varepsilon}(t) \text{ for some } q_L^A, q_U^A, q^B \in [0, 1]^{K_q}\} & = \mathbf P_{B, \varepsilon}(t)~.
\end{align}
In particular, both sets are nonempty because $t \in h(\mathbf P_{B, \varepsilon})$. Both are also compact polyhedra, and $\rho(p) \geq \varepsilon > 0$ on both, so each inner objective in \eqref{eq:ratio-comparison-lower}--\eqref{eq:ratio-comparison-width} is continuous on its feasible set and attains a finite maximum.

To prove \eqref{eq:ratio-comparison-lower}, fix $p \in \mathbf P_{B, \varepsilon}(t)$ and a lower piece $1 \leq k \leq K_{L, B}$. Since $\rho(p) > 0$ and $\ell_{Bk}(p)$ are fixed, maximizing $(\ell_{Bk}(p) - a' q^A)/\rho(p)$ over $q^A \in \mathcal Q_A(p)$ minimizes $a' q^A$, and the maximum is $(\ell_{Bk}(p) - L_A(p))/\rho(p)$. As in the proof of Theorem \ref{prop:comparison-LP}, the vector $q^B$ imposes no further restriction on $q^A$. Consequently, by \eqref{eq:R-1},
\[ \max_{(p, q^A, q^B) \in \mathcal F_\varepsilon(t)} \frac{\ell_{Bk}(p) - a' q^A}{\rho(p)} = \max_{p \in \mathbf P_{B, \varepsilon}(t)} \frac{\ell_{Bk}(p) - L_A(p)}{\rho(p)}~, \]
and hence
\begin{align*}
\max_k \max_{(p, q^A, q^B) \in \mathcal F_\varepsilon(t)} \frac{\ell_{Bk}(p) - a' q^A}{\rho(p)} & = \max_{p \in \mathbf P_{B, \varepsilon}(t)} \max_k \frac{\ell_{Bk}(p) - L_A(p)}{\rho(p)} \\
& = \max_{p \in \mathbf P_{B, \varepsilon}(t)} \frac{L_B(p) - L_A(p)}{\rho(p)} = D_L^{\mathrm{rat}}(t)~,
\end{align*}
where the second equality follows from $\max_k \ell_{Bk}(p) = L_B(p)$ and $\rho(p) > 0$, and the third follows from the definition of $D_L^{\mathrm{rat}}(t)$ and the expression for $\Theta_m^{\mathrm{rat}}(p)$. Similarly, we can prove \eqref{eq:ratio-comparison-upper}. To prove \eqref{eq:ratio-comparison-width}, fix $p \in \mathbf P_{B, \varepsilon}(t)$. By \eqref{eq:W-3}, \eqref{eq:W-4}, and $\rho(p) > 0$,
\[ \max_{k, j} \max_{q_L^A, q_U^A \in \mathcal Q_A(p)} \frac{a' q_U^A - a' q_L^A + \ell_{Bk}(p) - u_{Bj}(p)}{\rho(p)} = \frac{[U_A(p) - L_A(p)] - [U_B(p) - L_B(p)]}{\rho(p)}~, \]
and \eqref{eq:ratio-comparison-width} follows from \eqref{eq:R-2} by interchanging the maxima over $(k, j)$ and $p$, as in the proof of \eqref{eq:comparison-W}.

Finally, each inner optimization in \eqref{eq:ratio-comparison-lower}--\eqref{eq:ratio-comparison-width} maximizes the ratio of an affine function of the optimization variables to the affine function $\rho(p)$ over $\mathcal F_\varepsilon(t)$ or $\mathcal F_{W, \varepsilon}(t)$, and each of these feasible sets is a nonempty polyhedron on which $\rho(p) \geq \varepsilon > 0$. The transformation of \citet{CharnesCooper1962} therefore converts each inner optimization into a linear program with the same optimal value; see \citet[Section 4.3.2]{boyd2004convex}. The variables of that linear program are $1/\rho(p)$ and the original optimization variables divided by $\rho(p)$. \qed

\section{Numerical Specifications} \label{app:numerical-specifications}

\subsection{Instrument exogeneity and monotonicity} \label{app:iv-domain-illustration}

For Figure \ref{fig:iv-domain}, we use the following family $p(\xi)$ of conditional probabilities, with the indices in $p_{yd \mid z}$ ordered as $(Y, D)$:
\begin{equation} \label{eq:iv-domain-family}
\begin{array}{c|cccc}
& p_{00 \mid z} & p_{01 \mid z} & p_{10 \mid z} & p_{11 \mid z} \\
\hline
z = 0 & \xi & 0.20 & 0.60 - \xi & 0.20 \\
z = 1 & 0.25 & 0.25 & 0.25 & 0.25
\end{array} , \qquad \xi \in [0.05, 0.55].
\end{equation}
Every distribution in this family can be rationalized by model $A$. All cells are strictly positive, and the first stage is fixed at $P \{D = 1 \mid Z = 1\} - P \{D = 1 \mid Z = 0\} = 0.1$. The testable restrictions for model $B$ are
\[ p_{y1 \mid 1} \geq p_{y1 \mid 0}, \qquad p_{y0 \mid 0} \geq p_{y0 \mid 1}, \qquad y \in \{0, 1\}. \]
Along this family, the first pair holds throughout, while the second pair requires $\xi \geq 0.25$ and $\xi \leq 0.35$. Thus, $p(\xi) \in \mathbf P_B$ if and only if $\xi \in [0.25, 0.35]$.

\paragraph{Average treatment effect.}
For $\theta(q) = \mathbb E_Q[Y(1) - Y(0)]$, the functions plotted in the left panel are
\begin{align*}
L_A(p(\xi)) & = \max\{\xi - 0.75, -0.50\}, & U_A(p(\xi)) & = \min\{\xi + 0.15, 0.50\}, \\
L_B(p(\xi)) & = \xi - 0.75, & U_B(p(\xi)) & = \xi + 0.15.
\end{align*}

\paragraph{Probability of benefit (PNS).}
For $\theta(q) = Q \{Y(1) = 1, Y(0) = 0\}$, the functions plotted in the right panel are
\begin{align*}
L_A(p(\xi)) & = \max\{0, \xi - 0.50\}, & U_A(p(\xi)) & = \min\{\xi + 0.20, 0.50\}, \\
L_B(p(\xi)) & = \max\{0, \xi - 0.30\}, & U_B(p(\xi)) & = \min\{\xi + 0.20, 0.50\}.
\end{align*}

For each parameter, these functions are defined throughout the displayed family, and $\Theta_A(p(\xi)) = [L_A(p(\xi)), U_A(p(\xi))]$, whereas
\[ \Theta_B(p(\xi)) =
\begin{cases}
[L_B(p(\xi)), U_B(p(\xi))], & \xi \in [0.25, 0.35], \\
\emptyset, & \xi \in [0.05, 0.25) \cup (0.35, 0.55].
\end{cases} \]
The model-$A$ bounds over the full displayed family are obtained from the response-type linear programs in Example \ref{ex:setup-iv}. For $p(\xi) \in \mathbf P_B$, these expressions specialize the sharp ATE bounds of \citet{balke1997bounds} and the sharp PNS bounds of \citet{kamat2019identifying}.

\subsection{Data combination with a total-variation restriction} \label{app:tv-pns-domain}

For Figure \ref{fig:tv-pns-domain}, the randomized trial in population $0$ gives
\[ p_{0, 1 \mid 0} = p_{0, 1 \mid 1} = 0.50, \]
and the observational probabilities in population $1$ are
\[ (p_{1, 00}, p_{1, 01}, p_{1, 10}, p_{1, 11}) = (0.10, 0.20, 0.10, 0.60), \]
where the indices in $p_{1, yd}$ are ordered as $(Y, D)$. These probabilities are held fixed throughout the figure. The target parameter is $\theta(q) = Q_0 \{Y(1) = 1, Y(0) = 0\}$.

The linear programs in Example \ref{ex:setup-data-combination} result in
\[ \Theta_\eta(p) =
\begin{cases}
[L_\eta(p), U_\eta(p)], & \eta \in [0.10, 1], \\
\emptyset, & \eta \in [0, 0.10),
\end{cases} \]
where
\[ L_\eta(p) = \max\{0, 0.20 - \eta\}, \qquad U_\eta(p) = \min\{0.50, 0.30 + \eta\}. \]
Note that these expressions for $L_\eta(p)$ and $U_\eta(p)$ are defined for every $\eta \in [0, 1]$, but only correspond to the endpoints of the identified set for $\eta \ge 0.10$.

Since the right-hand sides of the linear constraints are affine functions of $\eta$, the polyhedral argument underlying Theorem \ref{prop:sharp-envelopes} also applies jointly to $(p, \eta)$.

To see why $p \notin \mathbf P_\eta$ for $\eta < 0.10$, note that every $q_1$ rationalizing $p_1$ satisfies
\[ Q_1 \{Y(1) = 1\} \geq P_1 \{Y = 1, D = 1\} = 0.60, \]
while the trial identifies $Q_0 \{Y(1) = 1\} = 0.50$. Thus any pair $(q_0, q_1)$ that rationalizes $(p_0, p_1)$ must have $d_{\mathrm{TV}}(q_0, q_1) \geq 0.10$. This minimum is attainable, so $p \in \mathbf P_\eta$ if and only if $\eta \geq 0.10$.
\end{appendices}
\end{document}